\documentclass[11pt]{article}
\usepackage[margin=1in]{geometry}
\usepackage{amsmath,amssymb,amsthm,booktabs,array,longtable}
\usepackage[numbers,sort&compress]{natbib}
\usepackage{xcolor}
\newcounter{orderobservation}
\newcommand{\sosrunningexample}[2]{%
  \par\addvspace{.7\baselineskip}%
  \begingroup
  \setlength{\fboxsep}{7pt}%
  \noindent\colorbox{black!7}{%
    \begin{minipage}{\dimexpr\linewidth-2\fboxsep\relax}
      \small\normalfont\textbf{Running example\if\relax\detokenize{#1}\relax\else: #1\fi.}\enspace #2
    \end{minipage}}\par
  \endgroup
  \addvspace{.7\baselineskip}}
\usepackage{tikz}
\definecolor{revisiongreen}{RGB}{0,112,58} % Figure 2
\usepackage{float}
\floatstyle{ruled}
\newfloat{algorithm}{htbp}{loa}
\floatname{algorithm}{Algorithm}
\usepackage[hidelinks]{hyperref}
\newtheoremstyle{mainresult}{\topsep}{\topsep}{\itshape}{}%
  {\bfseries}{.}{ }{}
\theoremstyle{mainresult}
\newtheorem{maintheorem}{Main Theorem}
\theoremstyle{plain}
\newtheorem{theorem}{Theorem}[section]
\newtheorem{lemma}[theorem]{Lemma}
\newtheorem{proposition}[theorem]{Proposition}
\newtheorem{corollary}[theorem]{Corollary}
\theoremstyle{definition}
\newtheorem{definition}[theorem]{Definition}
\theoremstyle{remark}
\newtheorem{remark}[theorem]{Remark}

\title{(Almost) Tight Welfare Guarantees for Auctions with Interdependent Values\thanks{This project has been partially funded by the European Research Council (ERC) under the European Union's Horizon Europe Program (FACT, grant agreement No.~101170373), by an Amazon Research Award, and by the Israel Science Foundation Breakthrough Program (grant No.~2600/24).}}
\author{Michal Feldman\thanks{Blavatnik School of Computer Science and AI, Tel Aviv University; Email: mfeldman@tauex.tau.ac.il}}

\date{November 2026}
\begin{document}
% Use the standard math symbols for the two title notes.
\begingroup
\renewcommand{\textasteriskcentered}{\ensuremath{*}}
\renewcommand{\textdagger}{\ensuremath{\dagger}}
\maketitle
\endgroup

\begin{abstract}
We study welfare approximation in one of the most basic auction settings,
where a single item is sold to one of $n$ bidders. Values are
{\em interdependent}, so one bidder's signal can affect a rival's value.
Two extensively studied classes of interdependent valuations are those satisfying submodularity over signals (SOS) and those satisfying $c$-single crossing ($c$-SC). Despite extensive work on these classes, the best approximation factors achievable by truthful mechanisms have remained unknown. We establish (nearly) tight bounds under each of these assumptions alone, as well as under both assumptions simultaneously.

Under SOS, we prove that the tight approximation
factor for universally truthful mechanisms is $3$ { for $n\ge3$}, closing the gap between
the previous lower bound of $2$ and upper bound of $4$. 

{ Under $c$-SC, we give a
universally truthful mechanism with approximation factor at most
$1+c\ln n$, improving the previous $O_c(\sqrt n)$ guarantee for
arbitrary finite signal spaces. We complement this result with a lower bound of $\Omega((c-1)\log\log n)$ for every universally
truthful mechanism and every $c>1$, even with polynomially many signal levels per
bidder.}
Thus, under $c$-SC, no approximation guarantee depending solely on $c$ is possible.
Under both SOS and $c$-SC, we obtain a \emph{deterministic} truthful $c$-approximation, matching the known lower bound for deterministic mechanisms under $c$-SC alone.

Finally, when each bidder's value depends on her own signal and on at most one rival's signal, we show that the tight universally-truthful approximation factor equals the fractional
chromatic number of the dependency graph. This characterization requires neither SOS nor single crossing.

\end{abstract}

\section{Introduction}

Who should get a single item? This is the most basic allocation problem in auction theory. With private values, the second-price auction lets each bidder truthfully report her value and awards the item to the bidder who values it most~\cite{Vickrey1961}. Now suppose the item is a drilling right. One firm's geological survey may reveal more oil than expected, yet the firm that stands to gain most from the discovery may be a competitor with lower extraction costs. Reporting good news can then cost the firm that commissioned the survey the auction. Even for one item, decades of work on interdependent values have left open how much welfare a truthful mechanism can guarantee.

We study the signal model of interdependent values introduced by Milgrom and Weber~\cite{MW82}. Bidder $i$ privately observes a signal $s_i$. Her value for the item is $v_i(\mathbf{s})$, where $\mathbf{s}=(s_1,\ldots,s_n)$ is the vector of all bidders' signals. The functions $v_i$ are publicly known. We take a prior-free approach, requiring a welfare guarantee at every signal profile.

The obstacle to efficiency is that raising a bidder's signal can raise a competitor's value by more than her own. The highest-valued bidder can thus lose that distinction when she raises her report. If her own value also rises strictly, truthfulness precludes making her win at the lower report and lose at the higher one. Ordinary \emph{single crossing} (SC) rules this out. Under single crossing, an increase in a bidder's signal raises her own value by at least as much as it raises any rival's. Under this condition one can allocate efficiently and maintain ex-post incentive compatibility~\cite{Maskin1992,Ausubel1999,RTC16}. The drilling example illustrates why the condition may fail~\cite{DM00,EFFG18}.

One way to relax single-crossing is to allow a bounded violation. A valuation profile satisfies \emph{$c$-single-crossing} ($c$-SC), for $c\geq 1$, if for every pair of bidders $i,j$, every $\mathbf{s}_{-i}$, and every $s_i'\geq s_i$,
\begin{equation}\label{eq:intro-csc}
 v_j(s_i',\mathbf{s}_{-i})-v_j(s_i,\mathbf{s}_{-i})
 \leq c\bigl(v_i(s_i',\mathbf{s}_{-i})-v_i(s_i,\mathbf{s}_{-i})\bigr).
\end{equation}
The case $c=1$ recovers ordinary single-crossing; larger values allow greater departures from it. Eden et al.~\cite{EFFG18} introduced this relaxation for welfare approximation, obtaining a deterministic $c(n-1)$-approximation and randomized guarantees with better dependence on $n$. These results established that approximate single-crossing enables nontrivial guarantees, but left substantial dependence on the number of bidders.

A different approach restricts the way signals interact within valuations. Eden et al.~\cite{EFFGK19} introduced \emph{submodularity over signals} (SOS), which requires diminishing marginal contributions of signals. Formally, $v_i$ is SOS if for every coordinate $j$, every $s_j'\geq s_j$, and every $\mathbf{s}_{-j}\leq\mathbf{s}_{-j}'$ coordinatewise,
\begin{equation}\label{eq:intro-sos}
 v_i(s_j',\mathbf{s}_{-j})-v_i(s_j,\mathbf{s}_{-j})
 \geq v_i(s_j',\mathbf{s}_{-j}')-v_i(s_j,\mathbf{s}_{-j}').
\end{equation}
For example, separable valuations $v_i(\mathbf{s})=\sum_j g_{ij}(s_j)$, with nondecreasing $g_{ij}$, are SOS. Unlike single-crossing, SOS does not compare a signal's influence across bidders, and SOS valuations need not satisfy any finite $c$-SC condition.

{SOS also allows overlapping information. Suppose that two surveys provide estimates of demand, and a bidder uses the stronger estimate. Her value $v_i(\mathbf{s})=\max\{s_1,s_2\}$, for nonnegative signals, satisfies SOS. For example, raising $s_1$ from $2$ to $5$ adds $3$ when $s_2=1$, but only $1$ when $s_2=4$.}

The two assumptions therefore restrict different aspects of interdependence. Approximate single-crossing bounds how strongly one bidder's information affects a competitor relative to herself; SOS limits complementarities among distinct signals within a valuation. Neither implies the other. 

{These assumptions also have different implications for welfare.
Under SOS alone, Eden et al.~\cite{EFFGK19} show that random sampling gives a factor of $4$.
Their mechanism is \emph{universally truthful}: it draws a deterministic
ex-post truthful mechanism independently of the reported signals. The
welfare guarantee takes an expectation over this draw at each signal
profile. 
The lower bound of $2$ holds even under the weaker
requirement of \emph{truthfulness in expectation}, which means that
when the other bidders report truthfully, each bidder maximizes her
expected utility over the mechanism's random choices by reporting
truthfully~\cite{EFFGK19}.

Under $c$-SC alone, Eden
et al.~\cite{EFFG18} give a deterministic $c(n-1)$-approximation and a
universally truthful $2c^{3/2}\sqrt n$-approximation. With the
additional assumption they call concavity, which is SOS on the ordered
signal domains used here, their randomized guarantee improves to $2c$.}

We first study how well universally truthful mechanisms can approximate welfare under SOS alone. We then ask whether $c$-single crossing alone suffices to obtain a randomized approximation guarantee that depends only on $c$, regardless of the number of bidders. We also study what can be achieved when valuations satisfy both SOS and $c$-single crossing. Finally, we consider settings in which each bidder's value depends on the signal of at most one other bidder.

\subsection{Our Results}\label{sec:our-results}

\paragraph{Universally truthful mechanisms under SOS.}
Under SOS alone, no deterministic ex-post truthful mechanism guarantees
a finite worst-case approximation factor, even with two bidders and a
single binary signal~\cite{EFFG18}. For universally truthful mechanisms,
the previous bounds left a gap between $2$ and $4$~\cite{EFFGK19}.
We close this gap by proving that the tight factor is $3$ for $n\ge3$.

\begin{maintheorem}[Theorems~\ref{sosu:main} and~\ref{sosu:lower}]\label{thm:intro-sos-rand}
{For a single item with SOS valuations, there is a universally
ex-post truthful and individually rational mechanism with approximation
factor $3$. For each $n\ge3$, no universally truthful mechanism can
guarantee a factor strictly below $3$.}
\end{maintheorem}

{The mechanism visits bidders in a uniformly random order. A bidder
can win once a particular rival has been visited and her value on the
signals revealed so far meets two thresholds. The resulting allocation
is monotone for each visiting order (Theorem~\ref{sosu:main}).
For the matching lower bound, we construct a family of instances with
three bidders arranged on a cycle. Each bidder has a linear value that
depends only on her own signal and her successor's signal. These
instances rule out every approximation factor strictly better than $3$.
The same lower bound holds for every fixed $n>3$ by adding $n-3$
bidders with value zero and singleton signal spaces
(Theorem~\ref{sosu:lower}).}

\paragraph{Universally truthful mechanisms under $c$-SC.}
Under $c$-SC alone, the valuations may contain complementarities among
signals. Eden et al.~\cite{EFFG18} obtain the universally truthful
factor $2c^{3/2}\sqrt n$. { We improve the dependence on $n$ from
$\sqrt n$ to $\log n$ for every fixed $c>1$. Let
$H_n=\sum_{r=1}^n 1/r$ be the $n$th harmonic number.}

\begingroup
\begin{maintheorem}[Theorem~\ref{unres:log-main}]\label{thm:intro-no-sos}
For monotone $c$-SC valuations on arbitrary finite signal spaces,
a universally truthful and individually rational mechanism achieves
approximation factor $1+c(H_n-1)\le 1+c\ln n$.
\end{maintheorem}

In Appendix~\ref{app:improved-log}, we improve this bound to $2-1/c+c(H_n-H_2)$ for every $n\geq2$. For two bidders, this bound is tight even for mechanisms that are truthful in expectation and valuations that are additive (Proposition~\ref{param:lower}).
For any $n$ we can also choose uniform random allocation, with
factor $n$, whenever this gives a better bound. The choice depends
only on the public parameters $n$ and $c$.

Our next result establishes a lower bound of $\Omega((c-1)\log\log n)$ for universally truthful mechanisms for every fixed $c>1$.

\begin{maintheorem}[Theorem~\ref{unres:lower}]\label{thm:intro-no-sos-lower}
For every fixed $c>1$ and all sufficiently large $n$, there is an
$n$-bidder instance satisfying $c$-SC on which every universally
truthful mechanism has approximation factor
\mbox{$\Omega((c-1)\log\log n)$}. Each bidder has at most
polynomially many signal levels.
\end{maintheorem}

To our knowledge, this is the first lower bound under $c$-SC alone ruling out a universally truthful approximation guarantee depending solely on $c$ for every fixed $c>1$. Previously, the best known lower bound for randomized truthful mechanisms was $c$. For fixed $c>1$, closing the gap between $\log\log n$ and $\log n$ for guarantees uniform over all finite signal spaces remains open.

The lower bound reveals a sharp transition at $c=1$: ordinary single crossing permits efficient deterministic allocation, whereas for every fixed $c>1$, no universally truthful mechanism can guarantee a factor depending only on $c$. 

Interestingly, restoring SOS in addition to $c$-SC yields a deterministic approximation factor of $c$, independently of $n$, as we show next.
\par\endgroup

\paragraph{Deterministic mechanisms under SOS and $c$-SC.}
The next theorem shows that the additional SOS assumption enables a guarantee depending only on $c$, even for deterministic mechanisms.

\begin{maintheorem}[Theorem~\ref{det:main} and Proposition~\ref{det:lower}]\label{thm:intro-det}
For SOS valuations satisfying $c$-SC, there is a deterministic,
prior-free, ex-post IC and IR $c$-approximation. The factor is tight,
already for two bidders with binary signals.
\end{maintheorem}

The mechanism removes the factor depending on the number of bidders
from the general deterministic guarantee of \cite{EFFG18}, and thereby settles the problem.
The matching lower-bound example from that work is already additive,
so it also belongs to the SOS class. The mechanism uses new allocation
weights and applies to arbitrary finite signal domains.
Appendix~\ref{app:matroids} extends the deterministic $c$-approximation to matroid feasibility. For general downward-closed feasibility, Eden et al.~\cite{EFFGK19} already showed that the approximation factor must depend on the number of bidders: even under SOS and ordinary single crossing, every deterministic truthful mechanism has worst-case factor at least $n-1$. Appendix~\ref{app:impossibility} extends their lower bound to $c(n-1)$ under SOS and $c$-SC and gives a matching upper bound.

The deterministic guarantee depends on what the auctioneer knows. If bidders privately know both their valuation functions and their signals, no deterministic truthful mechanism has a finite approximation factor, even for two bidders with additive valuations and ordinary single crossing (Theorem~\ref{thm:private-functions-impossible} in Appendix~\ref{app:private-functions}). Earlier impossibilities cover private functions under single crossing~\cite[Example~1.1]{EGZ22} and known functions under SOS alone~\cite[proof of Theorem~4.2(a)]{EFFGK19}. The example in the appendix satisfies both restrictions simultaneously.

Randomization can further improve the deterministic factor when both SOS and $c$-SC hold. In Appendix~\ref{sec:sos-parameter}, we give a universally truthful and individually rational sampling mechanism with approximation factor $4c^2/(c+1)^2$, strictly smaller than $c$ for every $c>1$. Combining it with the SOS-only mechanism yields a factor of $\min\{4c^2/(c+1)^2,3\}$. The appendix also discusses the corresponding lower bounds.

\paragraph{Values depending on one rival's signal.}
Finally, we consider settings where each bidder's value may depend on
her own signal and on the signal of at most one other bidder. This
restriction reveals an exact connection between welfare approximation
and fractional graph coloring. Form the public dependency graph $G$ by
joining two bidders whenever one bidder's value may depend on the
other's signal. We show that the tight approximation factor for
universally truthful mechanisms is precisely the fractional chromatic
number of $G$.

% {Suppose that each bidder's value may depend on her own signal
% and on the signal of at most one other bidder. Join two bidders by an
% edge whenever one may depend on the other's signal. The resulting
% public graph $G$ determines the optimal guarantee.}

\begin{maintheorem}[Theorem~\ref{rival:main}]\label{thm:intro-one-rival}
{For monotone one-rival valuations, the tight
universally truthful approximation factor on $G$ is its fractional
chromatic number $\chi_f(G)$.}
\end{maintheorem}

{If $G$ is bipartite and has an edge, the factor is $2$.
If the shortest odd cycle has length $2r+1$, it is $(2r+1)/r$.
Thus a triangle gives the tight worst-case factor of $3$ for every
$n\ge3$, whereas a five-cycle gives $5/2$. The lower bounds hold even
for additive SOS valuations. When both SOS and $c$-SC hold, Theorem~\ref{rival:finite-c-main} determines the tight universally truthful factor as a function of $G$ and $c$.}

\begingroup
\subsection{Our Techniques}\label{sec:techniques}

\paragraph{A tight factor of three under SOS \textnormal{(Theorems~\ref{sosu:main} and~\ref{sosu:lower}).}}
A bidder's signal can both help determine whether she should win and
account for much of a rival's value.
Our mechanism visits bidders in a random order. At her turn, a bidder
is evaluated using only the signals visited so far. She must meet a
threshold independent of her own report, and a designated rival must
already have been visited. Raising her report can help her meet the
threshold, while making it no easier for anyone earlier in the order
to win. This gives truthfulness for each fixed order. The difficulty
is to recover enough welfare when the optimal bidder is evaluated
before all the signals that contribute to her value are available.

Fix the optimal bidder and her designated rival. Their positions split
the other bidders into three blocks. If the rival comes first, only
the signals in the last block are missing when the optimal bidder is
visited. SOS lets us bound the loss from omitting any block by the sum
of fixed marginal contributions of its members. Even when this loss is
small enough for the optimal bidder to meet her threshold, an earlier
bidder may already have won. Such an early win gives information about
other orders. For example, if a bidder wins in the middle block when the rival comes first,
moving the middle block to the end preserves every signal she used to
qualify. The new order must also allocate, possibly to someone else.
We use these implications to count welfare across the twelve
arrangements of the same three blocks and obtain one third of the
optimum.

For the matching lower bound, three bidders suffice. We construct
profiles in which almost all the welfare comes from one bidder, and
represent each profile by an edge of the profile graph. A deterministic
truthful rule cannot select the optimal bidder on two consecutive
edges. Raising the two winners' respective signals would force both to
win at the same profile. Thus every edge on which the rule succeeds
leaves the set of vertices with a successful outgoing edge. The
remaining challenge is to sample an edge that leaves any given set
with probability at most $1/3+o(1)$. The constant comes from the
directed cycle on the three bidders. For any subset of bidders, at
most one of its three arrows leaves the subset. To transfer this count
to the profile graph, we draw the two signal levels from opposite
halves of a block of consecutive levels. Choosing the block at a
uniformly random depth of a binary tree makes the two halves nearly
agree, on average, on the fraction of each bidder's vertices in the
set. The cycle count then bounds the success probability of every
deterministic truthful rule under the same distribution, so it also
bounds any lottery over such rules.

\paragraph{A logarithmic approximation under $c$-single crossing alone \textnormal{(Theorem~\ref{unres:log-main}).}}
Without SOS, a bidder's value may collapse when even one signal is
omitted. We instead ask what we can guarantee from the gap between
the two highest values in a sample of bidders. We choose the bidder
whose signal, when lowered to its minimum, leaves the smallest maximum
value among her sampled rivals. If a bidder other than the optimal
sampled bidder wins, lowering the winner's signal must reduce the
optimal bidder's value by at least the gap. By $c$-single crossing,
the winner's own value is therefore at least the gap divided by $c$.
This guarantee can be zero on a particular sample, even one of high
value. Its force comes from comparing different sample sizes. In a
random ordering, deleting the last of the first $j$ bidders reduces
the maximum by the gap if that bidder is the unique maximizer, and
by zero otherwise. The expected decrease conditional on the sample
is exactly the gap divided by $j$. { Giving a singleton weight one
and each prefix of size $j\ge2$ weight $c/j$ makes the welfare
guarantees telescope from the first bidder's value to the highest
value overall. A sharper rule for a pair lets us start the same sum
with the best value in a pair at a smaller total weight.}

\begingroup
\paragraph{\texorpdfstring{A $\log\log n$ lower bound under $c$-SC alone \textnormal{(Theorem~\ref{unres:lower}).}}{A log log n lower bound under c-SC alone.}}
Our lower bound relies on a hierarchical construction in which bidders advance randomly from the leaves of a tree toward its root. We associate higher values with bidders who advance further, while designing their signals so that deterministic monotone allocation rules rarely select such bidders. The main challenge is to reconcile these two objectives with $c$-single crossing.

To this end, we develop a combinatorial lemma that allows us to encode information about an advancing bidder in the signals of the bidders who remain behind, while preserving sufficiently many pairs of outcomes in which different bidders advance and all other signals remain unchanged. The latter property creates conflicts with allocation monotonicity, whereas the former allows us to construct valuations that reward advancement while satisfying $c$-single crossing. Combining these two properties yields a lower bound of $\Omega((c-1)\log\log n)$ for universally truthful mechanisms.
\par\endgroup

\paragraph{A tight deterministic $c$-approximation under SOS and $c$-single crossing \textnormal{(Theorem~\ref{det:main}).}}
Choosing a bidder of highest value can violate monotonicity. A winner
who raises her signal may increase a rival's value more than her own.
We give each bidder a bonus equal to $(c-1)$ times the portion of her
value attributable to her own signal, measured by lowering that signal
to its minimum. When she raises her signal, her resulting weight
increases by exactly $c$ times her value increase. SOS ensures that
no rival's bonus can grow in response, since the marginal contribution of
the rival's own signal can only fall. Hence the rival's weight grows
by at most her value increase, which $c$-single crossing bounds by the
increase in the original bidder's weight. A winner therefore keeps
her lead. Since each weight lies between the bidder's value and $c$
times that value, the same weights also give the welfare guarantee.

\paragraph{The tight factor for one-rival valuations \textnormal{(Theorem~\ref{rival:main}).}}
An independent set of the dependency graph is a set of bidders who
can compete for the item without affecting one another's values.
Within such a set we can truthfully choose a highest-valued bidder
using the full signal profile. The question is how often each bidder
can be included. A fractional coloring gives each bidder inclusion
probability at least $1/\chi_f(G)$, which suffices because including
an optimal bidder recovers the full optimum. For the converse, a
single edge gives the two-bidder lower bound. On a shortest odd cycle
of length $2r+1$, we extend the three-bidder construction. Success
on one profile precludes success on a neighboring profile. A symmetry
argument across signal levels turns these conflicts into an independent
set on the cycle. Such a set contains at most $r$ bidders, forcing
success probability at most $r/(2r+1)$ in the limit.
\par\endgroup

\subsection{Related Work}\label{sec:related-work}

{The economics literature distinguishes uncertainty about a common value from differences in how bidders value the same information. Wilson~\cite{Wilson1969} studied bidding for an asset of common but imperfectly known value when bidders have different information. Milgrom and Weber~\cite{MW82} developed a model encompassing private and common components of value and studied how affiliated signals affect bidding and revenue across auction formats. Maskin~\cite{Maskin1992} showed how single-crossing supports an efficient equilibrium in a two-bidder English auction. Dasgupta and Maskin~\cite{DM00} identified conditions for efficient auctions with one-dimensional private information, as well as obstacles with multidimensional information. Ausubel's generalized Vickrey auction charges winners using valuations at critical signals~\cite{Ausubel1999}. Krishna~\cite{Krishna2003} gave conditions for efficiency of an English auction with more than two asymmetric bidders. Perry and Reny~\cite{PR02} constructed a multi-unit auction with an efficient ex-post equilibrium under interdependent values and one-dimensional private information.}

Roughgarden and Talgam-Cohen~\cite{RTC16} develop an algorithmic
treatment of welfare and revenue with interdependent values.
We use their requirement of ex-post incentive compatibility for our welfare guarantees.

Eden, Feldman, Fiat, and Goldner~\cite{EFFG18} introduce $c$-SC and
provide deterministic and randomized approximation guarantees,
including a deterministic $c$-approximation for binary signals and
for two bidders. Their condition termed concavity is the
cross-coordinate diminishing-returns condition used here as SOS;
it is not ordinary concavity along each bidder's signal.
Their two-bidder deterministic lower bound is already additive,
and hence supplies tightness for our SOS deterministic theorem.

Eden, Feldman, Fiat, Goldner, and Karlin~\cite{EFFGK19} formulate SOS
for broader allocation models and obtain randomized factor $4$
for single-parameter downward-closed settings and for appropriate
separable-SOS combinatorial settings. For downward-closed feasibility, Theorem~B.1 of their full version gives a deterministic lower bound of $n-1$ under SOS and ordinary single crossing. In Appendix~\ref{app:impossibility}, we scale the external effects in their example to obtain the lower bound $c(n-1)$ and prove a matching upper bound. {For a single item, our mechanism improves their universally truthful guarantee from $4$ to $3$. Our matching lower bound strengthens their factor-$2$ impossibility for the class of universally truthful mechanisms.}

Gkatzelis et al.~\cite{GPPS21} also give prior-free guarantees for finite signal spaces. They study clock auctions and parameterize their bounds by the number of signal levels and the number of expertise groups, within which signals have symmetric effects. 
{ Our upper bound under $c$-SC in Section~\ref{sec:unrestricted}
is independent of the number of signal levels and allows all bidders'
signals to have asymmetric effects. Our lower bound shows that even
with public valuation functions and polynomially many signal levels,
$c$-SC alone cannot give a universally truthful approximation
depending only on $c$ for $c>1$.}

For SOS valuations, Amer and Talgam-Cohen~\cite{AT21} obtained the tight factor $2$ for binary signals, and Lu, Sun, and Zhou~\cite{LSZ22} obtained a factor of approximately $3.315$ for general signals. Both analyses use monotone allocation probabilities. For binary signals these probabilities also admit a universally truthful implementation~\cite{LMX26}.
For general signals, we improve the approximation factor
from approximately $3.315$ to $3$, even under the stronger requirement
of universal truthfulness.

For private valuation functions that each depend on at most $d$ rivals\textquoteright{} signals, Eden, Goldner, and Zheng~\cite[Theorem~4.1]{EGZ22} give a $2(d+1)$-approximation. For public valuation functions with $d=1$, Section~\ref{sec:one-rival} determines the tight universally truthful guarantee separately for each dependency graph.

For private valuation functions and private signals, Eden, Goldner, and Zheng~\cite{EGZ22} gave an $O(\log^2 n)$ welfare approximation under SOS. Eden et al.~\cite{EFGMM23} obtained a constant approximation, and Eden et al.~\cite{EFMM24} subsequently gave a factor of $5$ for a single item. Loiseau, Mauras, and Xu~\cite{LMX26} study the computational problem of finding an optimal truthful approximation when the valuation functions are given.

Revenue approximation and reductions from welfare have been studied
under further assumptions~\cite{CFK14,RTC16,EFFG18}.
With multidimensional interdependent types, truthful implementation of an efficient allocation can be impossible~\cite{JM01}.

\section{Model and Preliminaries}\label{sec:model}

\subsection{Signals, values, and welfare}
There are $n$ bidders and one indivisible item. Bidder $i$ observes a
private signal in a finite totally ordered set $S_i$, whose minimum
is denoted $0_i$. These symbols denote least elements and need not
be numerical zero. Write $N=[n]$, $S=\prod_i S_i$, and
$\mathbf{s}=(s_1,\ldots,s_n)$. Each valuation function
$v_i:S\to\mathbb R_{\ge0}$ is nondecreasing in every coordinate.
{ We place no common bound on the sizes of the finite sets $S_i$.}

% The main statements are formulated for arbitrary finite signal
% domains; no blanket extension to continuous domains is assumed.

% The case $n=1$ is immediate, so nontrivial statements take $n\ge2$.

For $A\subseteq N$, a notation such as
$(s_i,\mathbf{s}_A,\mathbf{0}_{-(A\cup\{i\})})$ retains the indicated
reported coordinates and replaces all other coordinates by their
minima. We also write $\mathbf{s}^{i0}=(0_i,\mathbf{s}_{-i})$.
\begingroup
At profile $\mathbf{s}$, the optimal welfare and the expected welfare
of an allocation rule $x$ are, respectively,
\[
 \operatorname{OPT}(\mathbf{s})=\max_{i\in N}v_i(\mathbf{s}),
 \qquad
 W(x,\mathbf{s})=\sum_{i\in N}x_i(\mathbf{s})v_i(\mathbf{s}),
\]
where $x_i(\mathbf{s})$ is bidder $i$'s probability of receiving the
item. For a named mechanism $\mathcal{A}$ with allocation rule
$x^{\mathcal A}$, we sometimes write
$W_{\mathcal A}(\mathbf{s})=W(x^{\mathcal A},\mathbf{s})$.
When $\mathcal A$ denotes the realized deterministic rule in a lottery,
$W_{\mathcal A}(\mathbf{s})$ is the welfare of that draw and
$\mathbb E[W_{\mathcal A}(\mathbf{s})]$ is the welfare of the lottery.
A rule is an $\alpha$-approximation if
$W(x,\mathbf{s})\ge \operatorname{OPT}(\mathbf{s})/\alpha$ at every
profile. The expectation is over the mechanism's random choices.
The guarantee is prior-free and holds automatically when
$\operatorname{OPT}(\mathbf{s})=0$.
\endgroup

\subsection{Mechanisms and truthfulness}
\begingroup
A deterministic direct mechanism specifies an allocation and a payment
for every bidder at every reported profile $\mathbf b$. At most one
bidder receives the item, and the mechanism may withhold it.
Consequently, the allocation probabilities in any lottery satisfy
$\sum_i x_i(\mathbf b)\le1$. Write
$x_i(\mathbf b)\in\{0,1\}$ for bidder $i$'s allocation and
$p_i(\mathbf b)$ for her payment. At true profile $\mathbf s$, her
utility from the reports $\mathbf b$ is
$v_i(\mathbf s)x_i(\mathbf b)-p_i(\mathbf b)$.

\begin{definition}[Ex-post truthfulness and individual rationality]
A deterministic mechanism is \emph{ex-post incentive compatible}
(IC) if every bidder maximizes her utility by reporting her true
signal whenever the other bidders report truthfully. It is
\emph{ex-post individually rational} (IR) if every bidder's utility
at truthful reports is nonnegative. A randomized mechanism is
\emph{universally truthful} if it draws a deterministic ex-post IC
mechanism independently of the reports and runs it. The mechanisms
we construct satisfy IR for each draw.
\end{definition}

Throughout, when we call a randomized mechanism \emph{truthful}, we mean universally truthful. We state explicitly when a lower bound also holds under the weaker requirement of \emph{truthfulness in expectation}. This requires that at every true signal profile, when the other bidders report truthfully, no bidder can gain expected utility by misreporting. The expectation is over the mechanism's randomness and includes both the allocation and the payment.

\begin{definition}[Monotone allocations and critical bids]
A deterministic allocation rule $x$ is \emph{monotone} if, for every
bidder $i$ and fixed $\mathbf s_{-i}$, she keeps the item whenever she
raises a winning report. If any report wins for bidder $i$, her
\emph{critical bid} is the least winning report
\[
 b_i^*(\mathbf{s}_{-i})
 =\min\{t_i\in S_i:x_i(t_i,\mathbf{s}_{-i})=1\}.
\]
\end{definition}

The following implementation lemma allows us to focus on monotone allocation rules rather than payments in the subsequent sections. We include the proof for completeness. It follows the arguments of Roughgarden and Talgam-Cohen~\cite{RTC16} and Eden et al.~\cite[Propositions~1 and~2]{EFFG18}.

\begin{lemma}[Monotone implementation]\label{lem:implementation}
A feasible deterministic monotone allocation rule is ex-post IC and IR
when each loser pays zero and each winner $i$ pays her value at her
critical bid, $v_i(b_i^*(\mathbf{s}_{-i}),\mathbf{s}_{-i})$.
A report-independent lottery over these mechanisms is universally
truthful and IR.
\end{lemma}
\begin{proof}
Fix the other reports. If bidder $i$ has a critical bid, all her
winning reports give her the same item at the same price.
Her value at a signal below the threshold is at most this price,
and her value at a signal at or above the threshold is at least
this price. Thus truthful reporting maximizes her utility, including
when her value is constant on several signal levels. If she has no
winning report, her utility is always zero.
\end{proof}

For our lower-bound arguments, we use the following necessary condition on the allocation probabilities of truthful mechanisms.

\begin{lemma}[Necessary monotonicity]\label{lem:necessary-monotonicity}
Consider a mechanism that is truthful in expectation. Fix a bidder $i$, the signals $\mathbf s_{-i}$ of the other bidders, and two possible types of bidder $i$ with corresponding realized values $v,v'$ and allocation probabilities $x,x'$. Then
\[
(v'-v)(x'-x)\ge0.
\]
In particular, if $v'>v$, then $x'\ge x$.
\end{lemma}
\begin{proof}
Let $p,p'$ denote the corresponding expected payments, where the expectation is over the mechanism's random choices. Truthfulness in expectation implies
\[
vx-p\ge vx'-p'\qquad\text{and}\qquad v'x'-p'\ge v'x-p.
\]
Adding these inequalities and rearranging gives the result.
\end{proof}
Since universal truthfulness implies truthfulness in expectation, the lemma also applies to universally truthful and deterministic truthful mechanisms.
\endgroup

\subsection{Approximate single crossing and SOS}
\begin{definition}[$c$-single crossing; \cite{EFFG18}]
For $c\ge1$, valuations satisfy $c$-SC if for every $i,j$,
$\mathbf{s}_{-i}$, and $a_i<b_i$,
\begin{equation}\label{eq:csc}
 v_j(b_i,\mathbf{s}_{-i})-v_j(a_i,\mathbf{s}_{-i})
 \le c\bigl(v_i(b_i,\mathbf{s}_{-i})-v_i(a_i,\mathbf{s}_{-i})\bigr).
\end{equation}
Ordinary single crossing is the case $c=1$.
\end{definition}
On finite chains it is enough to check adjacent levels, by telescoping.

\begin{definition}[Submodularity over signals; \cite{EFFGK19}]
A valuation $v_j$ is SOS if, whenever $\mathbf{u}_{-i}\le
\mathbf{z}_{-i}$ and $a_i<b_i$,
\begin{equation}\label{eq:sos}
 v_j(b_i,\mathbf{u}_{-i})-v_j(a_i,\mathbf{u}_{-i})
 \ge v_j(b_i,\mathbf{z}_{-i})-v_j(a_i,\mathbf{z}_{-i}).
\end{equation}
A valuation system is SOS when every bidder's valuation is SOS.
\end{definition}

SOS constrains interaction across different signal coordinates; it
does not require concavity along a single coordinate.
For example, $\sum_i s_i^2$ is SOS on nonnegative grids, while
$s_1s_2$ is affine in each coordinate and fails SOS.
This is the finite-difference form of the condition called concavity
in Definition 4 of \cite{EFFG18}.

The assumptions are independent. The valuations
$v_1=s_1$, $v_2=C s_1+s_2$ are additive and hence SOS, but fail
$c$-SC whenever $C>c$. Taking $v_1=0$ and $v_2=s_1$ gives SOS
valuations with no finite valid $c$. Conversely,
$v_1=v_2=s_1s_2$ on binary domains satisfies ordinary single
crossing and fails SOS.

{
\section{Tight universally truthful approximation under SOS}\label{sec:sosu}\label{sec:sos-random}

Recall that under SOS alone, the worst-case approximation factor of
every deterministic ex-post truthful mechanism is unbounded, even for
two bidders~\cite{EFFG18}. For randomized mechanisms, Eden et al.~\cite{EFFGK19} gave a
universally truthful $4$-approximation and a lower bound of $2$ that
holds even for truthfulness in expectation. We close this gap for universally truthful mechanisms, showing that the tight factor is $3$ for every $n\ge3$, $2$ for two bidders, and $1$ for one bidder.

\begin{theorem}\label{sosu:main}
For a single item with SOS valuations and finite ordered signal spaces, there is a universally ex-post truthful and individually rational mechanism that, at every signal profile $\mathbf s$, obtains expected welfare at least $\operatorname{OPT}(\mathbf s)/\min\{n,3\}$.
For each fixed $n$, this factor is tight, even for valuations additive in the signals.
\end{theorem}

Section~\ref{sosu:mechanism} presents the mechanism and proves universal
truthfulness and individual rationality. Section~\ref{sec:case} proves
the welfare guarantee using lemmas established in
Section~\ref{sec:scan-three}.
Section~\ref{sosu:impossibility} proves the matching lower bound.

\begin{remark}
With binary signals the tight universally truthful SOS factor is already $2$ for $n\ge2$. Amer and Talgam-Cohen~\cite{AT21} give monotone allocation probabilities attaining this factor, and binary-signal integrality~\cite[Propositions~4.2 and~4.6]{LMX26} gives a lottery over deterministic monotone allocations with those same probabilities. If the rule withholds with positive probability, assign that probability to a zero-valued dummy bidder with an uninformative signal before applying integrality. Thus the lower bound of $3$ for $n\ge3$ requires more than two signal levels.
\end{remark}

\subsection{The allocation rule}\label{sosu:mechanism}

For $A\subseteq N$, let $\mathbf s^A$ retain the coordinates in $A$ and set the others to their minima. Write $\mathbf s^{-i}=\mathbf s^{N\setminus\{i\}}$. Algorithm~\ref{alg:sos-scan} treats $n\le2$ separately. For $n\ge3$, it uses the following scores.

We call bidder $j$ a \emph{source} when considering what her signal alone
tells us about her rivals' values. Her \emph{source score} is
\[
 D_j=\max_{k\ne j}v_k(\mathbf s^{\{j\}}).
\]
In words, $D_j$ is the highest value among $j$'s rivals when $j$'s
signal is kept at its reported level and every other signal is set to
its minimum. A rival attaining this maximum is $j$'s \emph{nominee}.
Fix tie-breaking orders for sources and nominees before reports are made.

Rank the bidders by decreasing $D_j$, breaking ties by the fixed order
for sources. We call this the \emph{source ranking}. Write $a$ and $b$
for the bidders ranked first and second, respectively. For each $i$, let $j_i$ be the first bidder other than
$i$ in the source ranking. Thus $j_a=b$, and $j_i=a$ for $i\ne a$.
Also define
\[
 h_i=\max_{k\ne i}v_k(\mathbf s^{-i}).
\]
Thus $h_i$ is the highest value among $i$'s rivals when $i$'s own signal
is set to its minimum and all other signals are kept at their reported
levels. In particular, $h_i$ is independent of $i$'s report.

The mechanism draws a uniformly random permutation of the bidders,
independently of their reports. We call this the \emph{visiting order}.
Bidder $i$ can win only if $j_i$ precedes her in the visiting order.
When the scan reaches $i$, her \emph{prefix value} is her value with
the signals of all bidders visited through $i$ retained and all later
signals set to their minima.

\begin{algorithm}[H]
\caption{Allocation and payments under SOS}\label{alg:sos-scan}
\small
\begin{enumerate}
\setlength\itemsep{2pt}
\item If $n\le2$, give the item to a uniformly chosen bidder, charge all bidders zero, and stop.
\item Compute the scores $D_j$ and rank the bidders by decreasing score,
breaking ties by the fixed order for sources. For each bidder $i$, let
$j_i$ be the first bidder other than $i$ in this source ranking and set
$h_i=\max_{k\ne i}v_k(\mathbf s^{-i})$.
\item Draw the visiting order uniformly at random, independently of the
reports. Initialize the set of visited bidders $P=\varnothing$.
\item Visit each bidder $i$ in the visiting order.
  \begin{itemize}
  \setlength\itemsep{1pt}
  \item Set bidder $i$'s value threshold to $\tau_i=\max\{D_{j_i},h_i/2\}$.
  \item If $j_i\in P$ and $v_i(\mathbf s^{P\cup\{i\}})\ge\tau_i$, give $i$ the item and stop the scan.
  \item Otherwise, add $i$ to $P$ and continue.
  \end{itemize}
\item If the scan ends without a winner, withhold the item. Charge each loser zero. For the realized visiting order, charge the winner, if any, her value at her lowest winning report, holding the other reports fixed.
\end{enumerate}
\end{algorithm}

\sosrunningexample{}{%
Consider a setting with Five bidders and  binary signals. Let
\[
 v_2(\mathbf s)=s_1+s_2+2s_3+s_4+5s_5,\qquad
 v_3(\mathbf s)=6s_1,\qquad v_1=v_4=v_5=0.
\]
At $\mathbf s=(1,1,1,1,1)$, bidder 2 is efficient with value $10$.
With only bidder 1's signal retained, bidders 2 and 3 have values
$1$ and $6$, respectively. Thus $D_1=6$ and bidder 3 is bidder 1's
nominee. The source ranking is $1,5,3,4,2$, with scores $6,5,2,1,0$.
In particular, $j_2=1$, whereas $j_1=5$. Setting bidder 2's signal
to zero leaves bidder 3 with value $6$, so $h_2=6$. To win, bidder 2
needs bidder 1 to precede her in the visiting order, and her prefix
value must be at least $\max\{6,6/2\}=6$.}

We first establish that the scan defines a monotone allocation rule for each fixed visiting order.

\begin{lemma}\label{lem:scan-truth}
The mechanism is universally ex-post truthful and individually rational.
\end{lemma}
\begin{proof}
For $n\le2$, the choice of winner is independent of the reports and
all payments are zero. Suppose $n\ge3$. Fix a visiting order and the
reports of all bidders other than $i$. Suppose $i$ wins and raises her
report. We show that the scan still reaches $i$ and that she still wins.

Consider a bidder $\ell$ who precedes $i$ in the visiting order, and
let $P_\ell$ be the set of bidders preceding $\ell$. Bidder $\ell$'s
prefix value $v_\ell(\mathbf s^{P_\ell\cup\{\ell\}})$ stays the same because
$i$'s signal is set to its minimum in this profile. By monotonicity
of the valuations, $h_\ell$ can only increase. Also, $D_j$ depends
only on $s_j$, so the only source score that can change is $D_i$,
and it can only increase. Thus $D_{j_\ell}=\max_{j\ne\ell}D_j$ can
only increase. If $j_\ell$ stays the same, the condition
$j_\ell\in P_\ell$ is unchanged, and $\ell$ faces a weakly higher
threshold with the same prefix value. If $j_\ell$ changes, fixed
tie-breaking implies that its new value is $i$. In that case the
condition $j_\ell\in P_\ell$ fails, since $i$ comes later.
Consequently every bidder who preceded $i$ and failed to win still
fails, and the scan reaches $i$.

At $i$'s turn, $j_i$ and its score $D_{j_i}$ depend only on the
scores of bidders other than $i$. The same bidder $j_i$ therefore
still precedes $i$, and the threshold $\max\{D_{j_i},h_i/2\}$
is unchanged, since $h_i$ is also independent of $s_i$.
Bidder $i$'s prefix value can only increase, so she still wins.
This proves monotonicity for every fixed visiting order.
Lemma~\ref{lem:implementation} gives ex-post truthfulness and
individual rationality with the stated payments. Since the visiting
order is drawn independently of the reports, the mechanism is
universally ex-post truthful and individually rational.
\end{proof}

\subsection{The welfare guarantee}\label{sec:case}

In this section we establish the welfare guarantee of the mechanism.

\begin{proposition}[Welfare guarantee]\label{prop:sos-scan-welfare}
For every signal profile $\mathbf s$, Algorithm~\ref{alg:sos-scan} obtains
expected welfare at least $\operatorname{OPT}(\mathbf s)/\min\{n,3\}$.
\end{proposition}
\begin{proof}
If $n\le2$, the algorithm gives the item to a uniformly chosen bidder, so
its expected welfare is $\frac1n\sum_i v_i(\mathbf s)\ge
\operatorname{OPT}(\mathbf s)/n$. Assume henceforth that $n\ge3$.
It suffices to show that the expected welfare is at least
$\operatorname{OPT}(\mathbf s)/3$.

Fix a signal profile $\mathbf s$, and let $i^\star$ be a bidder of
maximum value at $\mathbf s$. If $v_{i^\star}(\mathbf s)=0$, the
welfare guarantee is immediate. Otherwise, divide all values by
$v_{i^\star}(\mathbf s)$, so that the optimal welfare is $1$.
Since setting signals to their minima can only weakly decrease
bidders' values, $D_j\le1$ for every $j$ and $h_i\le1$ for every $i$.

Write $d=D_a$, and let $\nu_a$ denote $a$'s nominee. Thus
$v_{\nu_a}(\mathbf s^{\{a\}})=d$. Let $r=j_{i^\star}$ be the highest-ranked source
other than $i^\star$. Thus $r=b$ if $i^\star=a$, and $r=a$ otherwise.
Use $r$ and $i^\star$ as dividers in the visiting order. The other
bidders form three blocks, one before the first divider, one between the
dividers, and one after the second divider. Fix the
three blocks, including the order of bidders within each block, but
leave open which block goes where and which divider comes first.
There are six ways to arrange the blocks and two ways to place the
dividers. Since the visiting order is uniform, we can average over
these twelve arrangements with equal weight. If two or more blocks
are empty, exchanging them gives the same visiting order. Each
distinct order then occurs with the same multiplicity.

\begin{figure}[H]
\sosrunningexample{splitting the visiting order}{%
Recall that bidder 2 is efficient, with value $10$ and threshold $6$,
and that $r=a=1$. Consider the two visiting orders in
Figure~\ref{fig:sos-scan-blocks}. Both have the same three singleton
blocks $(3),(4),(5)$. Exchanging the middle and last blocks replaces
bidder 4's signal by bidder 5's in bidder 2's prefix. No earlier bidder
wins in either order.
\par\medskip
{\centering
\begin{tikzpicture}[x=1cm,y=1cm,font=\small]
  % Retained coordinates through bidder 2 form the shaded prefix.
  \fill[black!18] (0,0) rectangle (6.8,1.3);
  \fill[white] (6.8,0) rectangle (14.15,1.3);
  \draw[black!60] (0,0) rectangle (14.15,1.3);
  \draw[black!60] (0,.65) -- (14.15,.65);
  \foreach \x in {1.7,3.4,5.1,6.8,8.9}
    \draw[black!45] (\x,0) -- (\x,1.3);
  \node at (.85,1.6) {Before $r$};
  \node at (2.55,1.6) {$r$};
  \node at (4.25,1.6) {Between};
  \node at (5.95,1.6) {$i^\star$};
  \node at (7.85,1.6) {Last block};
  \node at (11.525,1.6) {\footnotesize Does bidder 2's prefix value reach $6$?};
  \foreach \x/\topentry/\bottomentry in {.85/3/3,2.55/1/1,4.25/4/5,5.95/2/2,7.85/5/4}{
    \node at (\x,.975) {$\topentry$};
    \node at (\x,.325) {$\bottomentry$};}
  \node at (11.525,.975) {$1+1+2+1=5<6$ (skip)};
  \node at (11.525,.325) {$1+1+2+5=9\ge6$ (wins)};
\end{tikzpicture}\par}
\caption{The shading marks the signals retained at bidder 2's turn.
The last block contains the one omitted signal.}
\label{fig:sos-scan-blocks}}
\end{figure}

\paragraph{What does omitting one block cost?}
Retain $r,i^\star$, then add the other signals in any fixed order. Let $w_i$ be the increase in $i^\star$'s value when $i$ is added. These nonnegative weights sum to
\[
 W=1-v_{i^\star}(\mathbf s^{\{r,i^\star\}})\le1.
\]
For any set $T\subseteq N\setminus\{r,i^\star\}$, omitting the signals
of the bidders in $T$ reduces $i^\star$'s value by at most
$w(T)=\sum_{i\in T}w_i$. To see this, start with $r$ and $i^\star$
and add the remaining signals in the same order as before, skipping
the bidders in $T$. By SOS, each signal added contributes at least its
original increment. This gives
$v_{i^\star}(\mathbf s^{N\setminus T})\ge 1-w(T)$.

Suppose $r$ precedes $i^\star$, and let $C$ be the block after
$i^\star$. At her turn, the only signals omitted from her prefix are
those in $C$. Taking $T=C$ in the bound above, her prefix value is at
least $1-w(C)$. Let $\tau=\tau_{i^\star}$ be the efficient
bidder's value threshold. We call a block \emph{good} if omitting it
leaves this lower bound at or above $\tau$. Whenever $r$ precedes $i^\star$ and
the last block is good, $i^\star$ wins if the scan reaches her.

\sosrunningexample{good last blocks}{%
The signals of bidders 1 and 2 alone give bidder 2 value $2$.
The other three signals contribute $2$, $1$, and $5$, respectively,
for bidders 3, 4, and 5. Because her valuation is additive, the
weight of the omitted block is exactly the value she loses. To
retain value at least $6$ out of $10$, she can lose at most $4$.
Thus $(3)$ and $(4)$ are good last blocks, while $(5)$ is not.}

We distinguish two cases according to whether the efficient bidder
$i^\star$ is also the highest-ranked source $a$.

\paragraph{Case 1. The efficient bidder is the highest-ranked source ($a=i^\star$).}
Here $r=b$. Every other bidder $i$ has $j_i=i^\star$, so no bidder
can win before $i^\star$ is visited. Suppose first that $d<1/2$.
Since $D_b\le d$ and $h_{i^\star}\le1$, the threshold of $i^\star$
is $\tau=\max\{D_b,h_{i^\star}/2\}\le1/2$. The three block weights
are nonnegative and sum to at most $1$, so at least two blocks weigh
at most $1/2$. If $b$ precedes $i^\star$ and either of these blocks
comes last, then $i^\star$ has prefix value at least $1-1/2=1/2$ and
wins. For each of the two choices of last block, the remaining two
blocks can appear in either order. Thus $i^\star$ wins in at least
four of the twelve equally likely arrangements. Since her full value
is $1$, the expected welfare is at least $4/12=1/3$.

Suppose $d\ge1/2$, and write $i\prec j$ when $i$ is visited before $j$. Whenever $i^\star\prec\nu_a$, bidder $\nu_a$ wins if the scan reaches her, and any winner is worth at least $d$. A win by $i^\star$ contributes at least another $1-d$. On $b\prec i^\star$, she can lose only if the last block $C$ weighs more than $1-d$, since $\tau\le d$. Each remaining bidder $j$ belongs to this omitted block on $b\prec i^\star$ exactly when $b\prec i^\star\prec j$, an event of probability $1/6$. Thus
\[
 (1-d)\Pr[i^\star\text{ wins}]
 \ge \frac{1-d}{2}-\mathbb E[\mathbf 1_{\{b\prec i^\star\}}w(C)]
 =\frac{1-d}{2}-\frac W6.
\]
Adding $d\Pr[i^\star\prec\nu_a]=d/2$ gives expected welfare at least $1/2-W/6\ge1/3$.

\paragraph{Case 2. A different bidder is the highest-ranked source ($a\ne i^\star$).}
Here $r=a$, so $i^\star$ can win only if $a$ precedes her in the visiting
order. We first bound the welfare when another bidder wins. If $a$ wins,
her value is at least $\tau_a=\max\{D_b,h_a/2\}$.
Call the bidders in $N\setminus\{a,i^\star\}$ \emph{ordinary}. Every
ordinary bidder $i$ has $j_i=a$, so if she wins, her value is at least
$D_a=d$. Her value must also be at least $h_i/2$. To bound $h_i$,
observe that by SOS, setting $i$'s signal to its minimum reduces
$i^\star$'s value by at most $v_{i^\star}(\mathbf s^{\{i\}})\le D_i\le d$.
Thus $v_{i^\star}(\mathbf s^{-i})\ge 1-d$. Since $i^\star$ is a rival
of $i$, we have $h_i\ge 1-d$. Every ordinary winner therefore has value
at least
\[
 L=\max\{d,(1-d)/2\}\ge 1/3.
\]

Fix the signal profile and consider a single visiting order. If
$i^\star$ wins, the welfare is $1$. If $a$ wins, the welfare is at least
$\tau_a$, and if an ordinary bidder wins, it is at least $L$. If the mechanism
withholds the item, the welfare is zero. Taking expectations over the
visiting order gives
\[
 \mathbb E[\mathrm{welfare}]
 \ge \Pr[i^\star\text{ wins}]
 +\tau_a\,\Pr[a\text{ wins}]
 +L\,\Pr[\text{an ordinary bidder wins}].
\]
Let $\Phi(u,v)$ denote the expression on the right with $\tau_a$ and $L$
replaced by $u$ and $v$, respectively. \emph{It suffices to prove
that $\Phi(\tau_a,L)\ge 1/3$.} We allow the two weights to vary because the
counting arguments below give bounds on $\Phi$ for simpler choices
of $u$ and $v$. Changing the weights leaves the winning probabilities
unchanged, so $\Phi$ is affine and nondecreasing in both arguments.
We use these properties to obtain the desired bound at $(\tau_a,L)$.

We next bound the total block weight $W$ and the individual weights $w_i$.
Since $i^\star\ne a$, bidder $i^\star$ is among the rivals in the maximum
defining $h_a$, so $v_{i^\star}(\mathbf s^{-a})\le h_a$. Moreover,
$\tau_a=\max\{D_b,h_a/2\}$ gives $h_a\le 2\tau_a$. As $i^\star$'s full value
is $1$, adding $a$'s signal to $\mathbf s^{-a}$ increases her value by
at least $1-2\tau_a$. By SOS, adding the same signal when all other signals
are at their minima gives at least as large an increase. Hence
$v_{i^\star}(\mathbf s^{\{a\}})\ge 1-2\tau_a$. This gives both
$d\ge 1-2\tau_a$, since $i^\star$ is a rival of $a$, and $W\le 2\tau_a$,
since retaining $a$ and $i^\star$ leaves value at least $1-2\tau_a$.
For the individual weights, each ordinary bidder $i$ satisfies
\[
 w_i\le v_{i^\star}(\mathbf s^{\{i\}})\le D_i\le D_b\le \tau_a.
\]
The first inequality follows from SOS, and $D_i\le D_b$ because $b$
is second in the source ranking.

If $d\ge 1/2$ and $\tau_a+d\ge 1$, Lemma~\ref{sosu:nominee} gives the desired
bound directly. Indeed, $\tau_a\ge 1-d$ and $L\ge d$, so
\[
 \Phi(\tau_a,L)\ge \Phi(1-d,d)\ge 1/3.
\]

In every remaining case, \emph{at least two of the three blocks are
good}. Recall that a block is good if its weight is at most $1-\tau_{i^\star}$. If $d<1/2$, then
$\tau_{i^\star}=\max\{d,h_{i^\star}/2\}\le 1/2$. Since the block weights sum to
at most $1$, at least two blocks weigh at most $1/2$ and are good.
If $d\ge 1/2$, then $\tau_{i^\star}=d$, and the remaining case has $\tau_a+d<1$.
The total block weight is then $W\le 2\tau_a<2(1-d)$, so at most one
block can weigh more than $1-d$.

Lemma~\ref{sosu:order-count} now gives $\Phi(1/3,1/3)\ge 1/3$.
If $\tau_a\ge 1/3$, this proves the desired bound, since $L\ge 1/3$ as
well. Suppose, then, that $\tau_a<1/3$. Since $L\ge d\ge 1-2\tau_a$, it
suffices to prove $\Phi(\tau_a,1-2\tau_a)\ge 1/3$.

If $d\ge 1/2$, Lemma~\ref{sosu:nominee} also gives $\Phi(0,1)\ge 1/3$.
By affinity,
\[
 \Phi(\tau_a,1-2\tau_a)
 =3\tau_a\,\Phi(1/3,1/3)+(1-3\tau_a)\,\Phi(0,1)\ge 1/3,
\]
where the two coefficients are nonnegative and sum to one.

Finally, suppose $d<1/2$. From $1-2\tau_a\le d<1/2$ we obtain
$1/4<\tau_a<1/3$. Apply Lemma~\ref{sosu:packing} to the scaled weights
$w_i/\tau_a$. Each is at most one, and their sum $W/\tau_a$ is at most two.
Thus, with probability at least $1/2$, every block has original
weight at most $3\tau_a/2<1/2$. On this event all three blocks are good.
We have shown that every split has at least two good blocks and that
all three are good with probability at least $1/2$. The second part
of Lemma~\ref{sosu:order-count}, applied with $u=\tau_a$, therefore gives
$\Phi(\tau_a,1-2\tau_a)\ge 1/3$.

This completes Case~2. In both cases the expected welfare is at least
$1/3$ after normalization. Returning to the original values,
Algorithm~\ref{alg:sos-scan} obtains expected welfare at least
$\operatorname{OPT}(\mathbf s)/3$ for $n\ge 3$. Together with the
bound for $n\le 2$, this proves the proposition.
\end{proof}

\subsection{Visiting orders and block weights}\label{sec:scan-three}

Case~2 of Section~\ref{sec:case} uses three lemmas. The first two
bound $\Phi$ by comparing visiting orders that use the same three
blocks. The third bounds the probability that all three blocks are good
when the visiting order is drawn at random.

Fix $a\ne i^\star$ and the three blocks, including the visiting order
within each block. For any arrangement $(A,B,C)$ of the blocks, write
\[
 F(A,B,C)=(A,a,B,i^\star,C),\qquad
 R(A,B,C)=(A,i^\star,B,a,C).
\]
We call these the \emph{forward} and \emph{reverse} orders, respectively.
In a forward order an ordinary bidder who wins before $i^\star$ must
belong to the middle block, since she can win only after $a$ is visited.

If the last block is good, $i^\star$ wins a forward order whenever the
scan reaches her. An earlier win contributes less to $\Phi$, but it also
guarantees wins in other arrangements of the same three blocks. The
proofs of Lemmas~\ref{sosu:order-count} and~\ref{sosu:nominee} use the
following two observations to count these additional allocations.
The first identifies a block that guarantees an allocation whenever
it comes last. The second uses this fact to identify two orders that
both allocate after an early win in a forward order.

\refstepcounter{orderobservation}\label{obs:marked-last}
\paragraph{Observation~\theorderobservation\ \textnormal{(A marked last block guarantees an allocation).}}
Mark a block if an ordinary bidder in it wins before $i^\star$ in some
forward order. Every order ending in a marked block allocates the item.
To see this, take an ordinary bidder who won in that block in the
original order. When the block is last, all bidders outside it precede
her, and its internal order is unchanged. Her prefix therefore contains
every bidder in her original winning prefix. If the scan reaches her,
$a$ has already been visited and her prefix value is at least as large
as before, so she wins. If the scan stops earlier, someone else wins.

\refstepcounter{orderobservation}\label{obs:early-pair}
\paragraph{Observation~\theorderobservation\ \textnormal{(An early win guarantees allocations in two paired orders).}}
If someone wins before $i^\star$ in $F(A,B,C)$, then both $F(A,C,B)$
and $R(A,C,B)$ allocate the item. If an ordinary bidder won, her block
$B$ is marked and comes last in both new orders, so Observation~\ref{obs:marked-last} applies. If $a$ won, then $b$
was in $A$ and $a$ met her value threshold with prefix $(A,a)$. In both
new orders $b$ still precedes $a$, and $a$'s prefix contains all of $A$.
Since every other bidder must have $a$ in her prefix to win, the scan
reaches $a$ and she wins in both orders.

\sosrunningexample{why a marked last block guarantees an award}{%
Take $A=(4)$, $B=(3)$, and $C=(5)$. In $F(A,B,C)=(4,1,3,2,5)$,
bidder 3 wins before bidder 2. Her prefix includes bidder 1's signal,
so her value is $6$, meeting her threshold. This marks $B=(3)$.
Place $B$ last. In $F(A,C,B)=(4,1,5,2,3)$, bidder 2 wins with
prefix value $8$. In $R(A,C,B)=(4,2,5,1,3)$, bidder 2 is visited
before bidder 1 and cannot win, but bidder 3 wins at the end.}

The next lemma translates the number of good blocks into a welfare guarantee by counting the possible arrangements of each split.

\begin{lemma}\label{sosu:order-count}
If every split has at least two good blocks, then $\Phi(1/3,1/3)\ge1/3$. If in addition all three blocks are good with probability at least $1/2$, then $\Phi(u,1-2u)\ge1/3$ for every $1/4\le u\le1/3$.
\end{lemma}
\begin{proof}
Fix $1/4\le u\le1/3$ and put $v=1-2u$, so $1/3\le v\le1/2$.
For a given split, sum the contributions to $\Phi(u,v)$ over its twelve
equally likely arrangements, assigning $1$ to a win by $i^\star$, $u$ to
a win by $a$, $v$ to an ordinary win, and zero to withholding. We show
that this sum is at least $6u+2$ if exactly two blocks are good and
$6u+6v$ if all three are good. At $u=1/3$ both bounds are four, giving
$\Phi(1/3,1/3)\ge4/12=1/3$. For smaller $u$ the latter bound is larger.
If all three blocks are good with probability at least $1/2$, the expected
sum is therefore at least the average of the bounds, $6u+1+3v=4$.

Suppose $a$ never wins a forward order in this split. Provisionally count
one for each forward order with a good last block. Unless an ordinary
bidder wins earlier, $i^\star$ wins such an order. An ordinary win
reduces the contribution by $1-v=2u$ and marks the middle block.
By Observation~\ref{obs:marked-last}, the two reverse orders ending in each
marked block both allocate the item, contributing at least $2u$ together.
With three good blocks, a marked block can be the middle block in at most
two counted orders. Hence the net loss per block is at most $4u-2u=2u$.
The total is at least $6-6u=6u+6v$. With two good blocks, a good middle
block can preempt in only one counted order, so its loss is covered.
A marked bad block can preempt twice, but the two forward orders ending
there contribute an additional $2v\ge2u$. This leaves at least
$4\ge6u+2$.

Now suppose that $a$ wins in some forward order. Its first block must be
the block $P$ containing $b$, and $a$ wins in both forward orders
starting with $P$. She also wins in the four reverse orders ending
outside $P$, where her prefix contains $P$. This accounts for $6u$.

Pair the four remaining forward orders by their first block. In each
pair, $P$ and another block exchange the middle and last positions.
\emph{Each pair contributes at least $2v$.} At least one of its two
last blocks is good. If $i^\star$ wins that order, she contributes
$1\ge2v$. If someone wins earlier, Observation~\ref{obs:early-pair} guarantees
an allocation in the other forward order as well. Since $a$ cannot win
either order, each allocation contributes at least $v$.

If $P$ is marked, the two remaining reverse orders end in $P$ and allocate the item by Observation~\ref{obs:marked-last}. Bidder $a$ cannot win there because $b$ comes later.
These orders contribute another $2v$, bringing the six remaining orders
to at least $6v\ge2$.
If $P$ is unmarked, a forward order with $P$ in the middle and a good
last block awards to $i^\star$. When $P$ is bad, there are two such
orders, contributing the required two. When $P$ is good, a pair with
both last blocks good contributes at least $1+v$. The two pairs
therefore contribute at least $(1+v)+2v\ge2$ with two good blocks and
at least $2(1+v)\ge6v$ with three.
\end{proof}

We next handle the case of a large contribution from bidder $a$ by exploiting the role of her nominee in the scan.

\begin{lemma}\label{sosu:nominee}
If $d\ge1/2$ and $a\ne i^\star$, then $\Phi(0,1)\ge1/3$ and $\Phi(1-d,d)\ge1/3$.
\end{lemma}
\begin{proof}
If the scan reaches $a$'s nominee $\nu_a$ after visiting $a$, then
$\nu_a$ wins. Her required source is $a$, and her prefix value is at
least $D_a=d$. Since $h_{\nu_a}\le 1$ and $d\ge 1/2$, this value
meets her threshold $\max\{D_a,h_{\nu_a}/2\}$. Whenever $a$ precedes
both $b$ and $\nu_a$, bidder $a$ cannot win and some other bidder does.
This event has probability at least $1/3$, proving the first bound.

For $d\ge2/3$, put $p=\Pr[a\prec\nu_a,\ a\text{ wins}]$. This event
requires $b\prec a\prec\nu_a$, so $p\le1/6$ (and $p=0$ if $b=\nu_a$).
Swapping $a$ and $\nu_a$ pairs each such order with a distinct order in
which $\nu_a\prec a$ and $a$ still wins, since the swap enlarges $a$'s
prefix and every other bidder can win only after $a$ is visited. On the remaining $a\prec\nu_a$
orders someone other than $a$ wins. Therefore
\[
 \Phi(1-d,d)\ge (1/2-p)d+2p(1-d)
 =d/2+(2-3d)p\ge1/3.
\]

For $1/2\le d\le2/3$, affinity and the first bound reduce the claim
to $\Phi(1/2,1/2)\ge1/3$. At least one block is good since the lightest
weighs at most $1/3$ and $\tau=d\le2/3$. If $\nu_a=i^\star$, then $i^\star$
wins if the scan reaches her after visiting $a$. Pair each $F(A,B,C)$ with $R(A,C,B)$.
If $i^\star$ wins the forward order, that order alone contributes one.
Otherwise someone wins before her and Observation~\ref{obs:early-pair} guarantees
that the reverse order also allocates the item, so the two orders
together contribute at least one. This gives $\Phi(1/2,1/2)\ge1/2$.

Now suppose $\nu_a\ne i^\star$, and write $B_\nu$ for the block
containing $\nu_a$. Count one unit for an ordinary win or a win by $a$,
and two for a win by $i^\star$. We need eight units over the twelve
orders. Count one unit in each of the four forward orders starting
outside $B_\nu$ and the two reverse orders ending in $B_\nu$, since
$a\prec\nu_a$ in each of them and someone must win.

Choose a good block $U$. If $U\ne B_\nu$, consider the two forward
orders starting in $B_\nu$, both still uncounted. One ends in $U$.
Either $i^\star$ wins that order, contributing two units, or Observation~\ref{obs:early-pair} guarantees allocations in both orders. If $U=B_\nu$,
take the two forward orders ending in $B_\nu$. Each supplies a second
unit if $i^\star$ wins. Otherwise Observation~\ref{obs:early-pair} gives an allocation in
the paired reverse order ending in the original middle block, supplying
the extra unit. These reverse orders end
in distinct blocks outside $B_\nu$, so both are new.
\end{proof}

\paragraph{The probability that all three blocks are good.}
To apply Lemma~\ref{sosu:order-count} in the subcase $d<1/2$, we need
all three blocks to be good with probability at least $1/2$. The next
lemma gives the required bound when applied to the scaled marginal
weights $w_i/\tau_a$ in Section~\ref{sec:case}.

The following packing bound controls the probability of a heavy block in a random split.

\begin{lemma}\label{sosu:packing}
Place labeled weights in $[0,1]$ and two separators in a uniformly random order. If the weights sum to at most two, then with probability at least $1/2$ each of the three blocks has weight at most $3/2$.
\end{lemma}
\begin{proof}
Call a block heavy if it weighs more than $3/2$. Suppose first that some weight $w$ is at least $1/2$. Every heavy block must contain $w$. Split the order at $w$ and the two separators. Conditional on the order of these three objects, the four intervening lists are exchangeable. The block containing $w$ consists of $w$ and its two neighboring lists. Exchange those lists with the other two. The old and new weights of this block sum to at most $2+w\le3$, so at most one can be heavy. This proves the bound.

It remains to reduce to this case. If all $m$ weights are below $1/2$, any two can be merged into one weight of at most one. We show that some merger weakly increases the probability of a heavy block. For $m\le2$ the claim of the lemma is immediate, so assume $m\ge3$.

Treat the separators as identical. Mark an adjacency of two weights, drawing uniformly from all (order, mark) pairs. Contracting the pair preserves the block weights and gives a uniformly chosen merger followed by a uniform order, since every contracted order has two expansions. It remains to see why marking can only increase the probability of a heavy block.

An order with $e$ empty blocks has $m-3+e$ eligible adjacencies. It therefore receives $m-3$ copies plus one copy for each empty block. Conditional on any specified block being empty, the two remaining lists form a uniform two-block order. The same two-block law is obtained by deleting a randomly chosen separator from the original order, which can only increase the maximum block weight. Thus each extra group of copies has heavy-block probability at least that of the original experiment. Some merger consequently weakly increases this probability. Induction on $m$ finishes the proof.
\end{proof}

\begin{remark}
The probability bound of $1/2$ in Lemma~\ref{sosu:packing} is tight.
Consider two unit weights and two separators in a uniformly random
order. The weights occupy a uniformly random pair of the four positions.
Three of the six pairs are adjacent. In those cases both weights lie
in the same block, giving it weight $2$. In the other three cases a
separator lies between the weights, so every block has weight at most
$1$. Thus all three blocks have weight at most $3/2$ with probability
exactly $1/2$.
\end{remark}

\subsection{A lower bound of three}\label{sosu:impossibility}

In this section we establish the tightness of the factor of $3$ using an instance with only three bidders and linear SOS valuations.

\begin{theorem}\label{sosu:lower}
For every fixed $n\ge 3$, the worst-case welfare approximation ratio of
every universally truthful mechanism for a single item is at least $3$,
even for linear SOS valuations and finite ordered signal spaces.
\end{theorem}

\begin{proof}
Fix $1\le\alpha<3$. We construct a finite three-bidder instance on
which every universally truthful mechanism obtains expected welfare
less than $\operatorname{OPT}(\mathbf s)/\alpha$ at some profile
$\mathbf s$. We first identify profiles at which almost all the welfare
comes from a single bidder. We then use truthfulness to bound how often
a mechanism can give the item to that bidder.

\paragraph{Signal levels and valuations.}
Number the bidders $1,2,3$ in cyclic order, so that bidder~1 follows
bidder~3. Fix $B>2$ and an integer $L\ge 1$, to be chosen at the end.
Each bidder has $m=2^L$ positive signal levels and can also report zero.
Writing $h(t)=B^{m-t}$ for $t\in[m]$, her signal space is
$\{0,h(1),\ldots,h(m)\}$. Thus $u<v$ means $h(u)>h(v)$, and in fact
$h(v)\le h(u)/B$. Bidder $i$ has value
\[
                  v_i(\mathbf s)=s_{i+1}+s_i/B.
\]
These valuations are linear and satisfy SOS. Each bidder's value is
strictly increasing in her own signal. Hence, by
Lemma~\ref{lem:necessary-monotonicity}, a winner under a deterministic
truthful mechanism must still win if only her signal increases.

\paragraph{The profile graph.}
We define the \emph{profile graph}, whose vertices are bidder--level
pairs and whose directed edges represent signal profiles. There is one
layer for each positive signal level. Layer $u$ contains the three
vertices $(1,u),(2,u),(3,u)$. A vertex $(a,u)$ means that bidder $a$
reports $h(u)$. For each pair $u<v$, draw an edge
$(a,u)\to(a+1,v)$ for each of the three choices of starting bidder
$a$. Here $a+1$ is the next bidder in cyclic order and $a+2$ is the
remaining bidder. The endpoints specify the two positive reports, and
the remaining bidder reports zero. Thus the edge represents
the profile
\[
            (s_a,s_{a+1},s_{a+2})=(h(u),h(v),0).
\]
At the profile represented by this edge, the bidder with signal zero,
$a+2$, has the highest value. Indeed, her successor is $a$, so her value
is $h(u)$. Bidders $a$ and $a+1$ have values $h(v)+h(u)/B$ and $h(v)/B$,
respectively. Both are at most $2h(u)/B<h(u)$, since $h(v)\le h(u)/B$
and $B>2$. Thus giving the item to anyone other than $a+2$ obtains at
most a $2/B$ fraction of optimal welfare.

\begin{figure}[htbp]
\centering
\begin{tikzpicture}[x=3.05cm,y=.82cm,font=\small,
  lb vertex/.style={draw=black!45,rounded corners=2pt,fill=white,
    inner xsep=4pt,inner ysep=2pt},
  lb marked/.style={draw=blue!55!black,very thick,fill=blue!5},
  lb edge/.style={->,>=stealth,draw=black!52},
  lb path/.style={->,>=stealth,draw=blue!55!black,line width=1.4pt}]
  \foreach \col/\bid in {0/1,1/2,2/3,3/1}{
    \foreach \lev in {1,...,4}{
      \node[lb vertex] (lb-\col-\lev) at (\col,-\lev) {$(\bid,\lev)$};
    }
  }
  \foreach \col/\lev/\bid in {0/1/1,1/2/2,2/3/3,3/1/1}
    \node[lb vertex,lb marked] at (lb-\col-\lev) {$(\bid,\lev)$};
  \foreach \col/\name in {0/Bidder 1,1/Bidder 2,2/Bidder 3,3/Bidder 1 (copy)}
    \node at (\col,-.28) {\name};
  \foreach \lev in {1,...,4}
    \node[anchor=east] at (-.24,-\lev) {Layer $\lev$};
  \foreach \col/\nextcol in {0/1,1/2,2/3}{
    \foreach \lo/\hi in {1/2,1/3,1/4,2/3,2/4,3/4}{
      \draw[lb edge] (lb-\col-\lo.east) -- (lb-\nextcol-\hi.west);
    }
  }
  \draw[lb path] (lb-0-1.east) -- (lb-1-2.west);
  \draw[lb path] (lb-1-2.east) -- (lb-2-3.west);
\end{tikzpicture}
\caption{The profile graph for $m=4$. Each row gives the signal-level index and
each column gives the bidder. The last column repeats the vertices of
the first to show the edges from bidder~3 to bidder~1. The two bold
arrows represent the profiles in the example.}\label{fig:sos-lower-graph}
\end{figure}
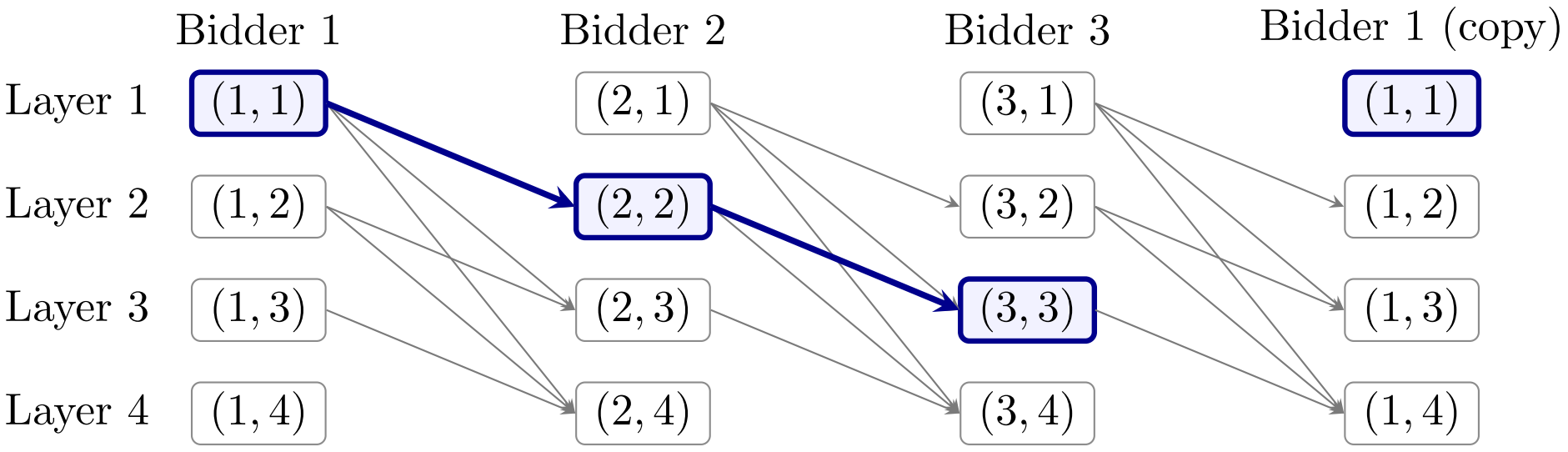

\paragraph{Example.}
Take $m=4$ and $B=3$, so the positive signal levels are $27,9,3,1$.
In Figure~\ref{fig:sos-lower-graph}, vertex $(2,3)$ means that bidder~2
reports the third level, $h(3)=3$. For instance, the edge
$(1,1)\to(2,3)$ represents the profile $(27,3,0)$ in bidder order
$1,2,3$. Now consider the two bold edges
$(1,1)\to(2,2)\to(3,3)$. They represent $(27,9,0)$ and $(0,9,3)$.
Their shared vertex $(2,2)$ says that bidder~2 reports $9$ in both.
At the first profile the bidders' values are $(18,3,27)$, so bidder~3
is efficient. If she wins, she must still win when her signal rises from
$0$ to $3$. At the second profile the values are $(9,6,1)$, so bidder~1
is efficient. If she wins, she must still win when her signal
rises from $0$ to $27$. Both changes lead to $(27,9,3)$, where only
one bidder can win.

\paragraph{From truthfulness to a directed cut.}
Fix a deterministic truthful mechanism and call an edge \emph{successful}
if the mechanism gives the item to the efficient bidder at the profile
it represents. As in the example, two consecutive edges
$(a,u)\to(a+1,v)\to(a+2,w)$ cannot both succeed. In bidder order
$a,a+1,a+2$, their profiles are $(h(u),h(v),0)$ and $(0,h(v),h(w))$.
Raising the efficient bidder's signal in each gives the same profile
$(h(u),h(v),h(w))$. Success on both would require bidders $a+2$ and
$a$ both to win there.

Partition the vertices into two sets. Put a vertex in $S$ if at least
one successful edge leaves it, and put all other vertices in $\bar S$.
The \emph{directed cut} from $S$ to $\bar S$ consists of all edges
that start in $S$ and end in $\bar S$. Every successful edge $x\to y$
crosses this cut. Indeed, $x$ belongs to $S$, and $y$ belongs to
$\bar S$ because a successful edge leaving $y$ would give two
consecutive successful edges. The cut may also contain an unsuccessful
edge $x\to y$, since a different successful edge leaving $x$ suffices
to put $x$ in $S$. Thus, under any distribution on edges, the probability
of success is at most the probability of crossing the directed cut.

\paragraph{A distribution on the edges of the profile graph.}
We use an auxiliary binary tree to sample the two signal-level indices
of an edge of the profile graph. We choose the starting bidder
independently. Our aim is a distribution under which every directed cut
of the profile graph has crossing probability at most $1/3+1/\sqrt L$.

Take a complete binary tree of depth $L$ and label its $m=2^L$ leaves
$1,\ldots,m$ from left to right. Leaf $t$ corresponds to layer $t$ of
the profile graph. Each tree node represents the contiguous block of
indices on the leaves below it. The two children of an internal node
represent the left and right halves of its block.

Choose a depth uniformly from $0,\ldots,L-1$, then choose a node
uniformly at that depth. This fixes two ranges of indices. Draw $u$
uniformly from the left child's block and $v$ uniformly from the right
child's block, independently. Since the entire left block precedes the
right block, $u<v$. Finally, choose $a$ uniformly from the three bidders,
independently of $u$ and $v$. Return the edge $(a,u)\to(a+1,v)$ of
the profile graph.

For example, Figure~\ref{fig:sos-edge-tree} shows the tree for $L=2$,
so $m=4$. Choosing the root gives $u\in\{1,2\}$ and $v\in\{3,4\}$.
Choosing the root's left child instead forces $u=1$ and $v=2$.

\begin{figure}[htbp]
\centering
\begin{tikzpicture}[x=1cm,y=1cm,font=\small,
  tree vertex/.style={circle,draw=black!65,fill=white,inner sep=0pt,minimum size=5.5mm}]
  \node[tree vertex,double,double distance=1pt] (root) at (0,1.8) {};
  \node[right=4pt] at (root.east) {chosen node};
  \node[tree vertex] (left) at (-1.6,.95) {};
  \node[tree vertex] (right) at (1.6,.95) {};
  \node[tree vertex] (one) at (-2.4,0) {$1$};
  \node[tree vertex] (two) at (-.8,0) {$2$};
  \node[tree vertex] (three) at (.8,0) {$3$};
  \node[tree vertex] (four) at (2.4,0) {$4$};
  \draw (root)--(left) (root)--(right) (left)--(one) (left)--(two)
        (right)--(three) (right)--(four);
  \node[below=2pt] at (two.south) {$u=2$};
  \node[below=2pt] at (three.south) {$v=3$};
\end{tikzpicture}
\caption{The auxiliary tree for $L=2$ samples the two signal-level
indices of an edge of the profile graph. In this draw, we choose the
root (double outline) and sample leaves $u=2$ and $v=3$ from its left
and right subtrees, respectively. If the independently sampled starting
bidder is $a=2$, the resulting edge is $(2,2)\to(3,3)$, the second bold
edge in Figure~\ref{fig:sos-lower-graph}.}
\label{fig:sos-edge-tree}
\end{figure}
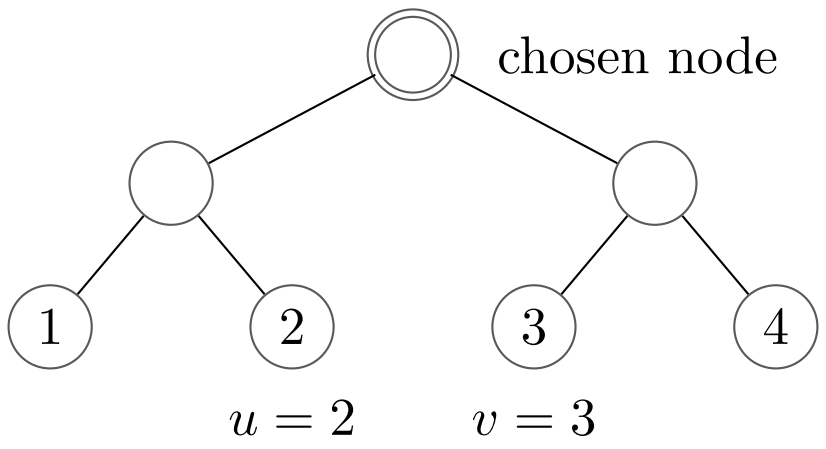

\paragraph{The crossing probability at a fixed tree node.}
Fix a set $S$ of vertices of the profile graph. We bound the probability
that the sampled edge starts in $S$ and ends outside $S$ by first
conditioning on the chosen node of the auxiliary binary tree. This fixes
the two blocks of leaf indices, say $I$ for the left child and $J$ for
the right child. The indices $u,v$ and the starting bidder $a$ are still
to be drawn.

For each bidder $a$, let $S_a=\{t\in[m]:(a,t)\in S\}$ be the set of
layers in which bidder $a$'s vertex belongs to $S$. Write
\[
       \ell_a=\frac{|I\cap S_a|}{|I|},
       \qquad
       r_a=\frac{|J\cap S_a|}{|J|}.
\]
For instance, if the root is chosen in Figure~\ref{fig:sos-edge-tree},
then $I=\{1,2\}$. If $(a,2)\in S$ and $(a,1)\notin S$, then
$\ell_a=1/2$.

Suppose first that the starting bidder is $a$. The edge leaves $S$
precisely when $(a,u)\in S$ and $(a+1,v)\notin S$. The first event
has probability $\ell_a$, since $u$ is uniform in $I$. The second has
probability $1-r_{a+1}$, since $v$ is uniform in $J$. These events are
independent because $u$ and $v$ are drawn independently. Thus, given
starting bidder $a$, the crossing probability is $\ell_a(1-r_{a+1})$.
Averaging over the three equally likely starting bidders gives
\[
 p:=\Pr[\text{the sampled edge leaves }S\mid\text{chosen tree node}]
   =\frac13\sum_{a=1}^3 \ell_a(1-r_{a+1}).
\]

\paragraph{Bounding the crossing probability.}
To bound $p$, consider the comparison quantity
\[
                     q:=\frac13\sum_{a=1}^3\ell_a(1-\ell_{a+1}).
\]
The expressions for $p$ and $q$ differ only in their second factor.
In $p$, the term $1-r_{a+1}$ is the probability that bidder $a+1$'s
vertex lies outside $S$ when its level is drawn from the right block.
In $q$, the term $1-\ell_{a+1}$ is the corresponding probability
when the level is drawn from the left block. We first show that
$q\le 1/3$ and then bound the difference $p-q$.

Consider a separate directed cycle whose vertices are the three bidders
and whose arrows are $1\to2$, $2\to3$, and $3\to1$. For each bidder
$a$, independently draw a level $t_a$ uniformly from the left block
$I$. Color bidder $a$ red if $(a,t_a)\in S$ and blue otherwise.
Thus bidder $a$ is red with probability $\ell_a$, independently of the
colors of the other two bidders.

Now choose one of the three arrows uniformly at random, independently
of the coloring. If the chosen arrow is $a\to a+1$, it goes from red
to blue with probability $\ell_a(1-\ell_{a+1})$. Averaging over the
three arrows, we see that $q$ is exactly the probability that the
chosen arrow goes from red to blue.

We can also compute this probability by fixing the coloring first.
If all three bidders have the same color, no arrow goes from red to
blue. If both colors appear, exactly one arrow goes from red to blue.
When there is a single red bidder, it is the arrow leaving her. When
there is a single blue bidder, it is the arrow entering her.
Thus the conditional probability is $0$ if all bidders have the same
color and $1/3$ if both colors appear. Averaging over the coloring gives
\[
             q=\frac13\,\Pr[\text{both colors appear}]\le\frac13.
\]

Returning to the actual crossing probability, we have
\[
 \begin{aligned}
 p-q
   &=\frac13\sum_{a=1}^3\ell_a(\ell_{a+1}-r_{a+1})\\
   &\le \frac13\sum_{a=1}^3|\ell_{a+1}-r_{a+1}|
    =   \frac13\sum_{a=1}^3|\ell_a-r_a|,
 \end{aligned}
\]
where the inequality uses $0\le\ell_a\le1$ and the last equality
uses cyclic indexing. Hence at the chosen tree node,
\[
                p\le\frac13+\frac13\sum_{a=1}^3|\ell_a-r_a|.
\]
It remains to bound the average of $|\ell_a-r_a|$ over the choice of
the tree node.

\paragraph{Averaging over depths.}
Fix a bidder $a$. Choose a leaf uniformly from the entire tree and
follow the path from the root to that leaf. At depth $j$, let $I_j$
be the block represented by the node on this path, and write
\[
                         P_j=\frac{|I_j\cap S_a|}{|I_j|}.
\]
At the root, $P_0=|S_a|/m$. At the leaf, $P_L$ is the indicator
that the chosen leaf belongs to $S_a$.

At an internal node on the path, let $\ell_a$ and $r_a$ be the
fractions for its two children. The children's blocks have the same
size, so $P_j=(\ell_a+r_a)/2$. Conditional on this node, the path
visits either child with probability $1/2$. Therefore
\[
 \mathbb E[P_{j+1}^2\mid I_j]-P_j^2
   =\frac{\ell_a^2+r_a^2}{2}
     -\left(\frac{\ell_a+r_a}{2}\right)^2
   =\frac{(\ell_a-r_a)^2}{4}.
\]
At each depth, the node visited by the path is uniform among the nodes
at that depth, since each has the same number of leaves below it.
Choosing $j$ uniformly from $\{0,\ldots,L-1\}$, independently of the
path, therefore gives exactly the node distribution used to sample
an edge of the profile graph. For a node drawn from this distribution,
\[
 \begin{aligned}
 \mathbb E[(\ell_a-r_a)^2]
   &=\frac4L\sum_{j=0}^{L-1}
     \bigl(\mathbb E[P_{j+1}^2]-\mathbb E[P_j^2]\bigr)\\
   &=\frac4L\bigl(\mathbb E[P_L^2]-P_0^2\bigr)
     =\frac4L P_0(1-P_0)
     \le\frac1L.
 \end{aligned}
\]
The sum telescopes, and $\mathbb E[P_L^2]=P_0$ because $P_L$ is the
indicator that a uniform leaf belongs to $S_a$. By Cauchy--Schwarz,
$\mathbb E[|\ell_a-r_a|]\le1/\sqrt L$. Applying this bound to each of
the three bidders and averaging $p$ over the chosen node gives
\[
        \Pr[\text{the sampled edge leaves }S]
             \le\frac13+\frac1{\sqrt L}.
\]
This bound holds for every set $S$ of vertices of the profile graph.

\paragraph{Returning to welfare.}
Under this distribution, each deterministic truthful mechanism succeeds
with probability at most $1/3+1/\sqrt L$. A universally truthful
mechanism draws its deterministic rule independently of the reports, so
averaging over this draw preserves the bound. A successful edge yields
optimal welfare, and every other edge yields at most a $2/B$ fraction
of optimal welfare. Therefore, averaging over both the sampled profile and the
mechanism's random choice of rule, the expected fraction of optimal
welfare is at most
\[
                      \frac13+\frac1{\sqrt L}+\frac2B.
\]
Since $\alpha<3$, choose $L$ and $B$ large enough that this quantity
is strictly less than $1/\alpha$. Consequently, at some signal profile $\mathbf s$ in the
support, the mechanism's expected welfare is strictly less than
$\operatorname{OPT}(\mathbf s)/\alpha$. This proves the three-bidder
lower bound. For any fixed $n>3$, append $n-3$ bidders of value zero
with singleton signal spaces. The same argument applies to the original
three bidders, and an award to an added bidder yields zero welfare.
\end{proof}

\paragraph{One or two bidders.}
For $n=2$, the matching lower bound of $2$ follows from
Eden et al.~\cite[Theorem~4.2(a)]{EFFGK19}. Their lower bound holds
already for two bidders with a single binary signal, even for
mechanisms that are truthful in expectation. Allocating to a uniformly
random bidder attains the factor of $2$. For $n=1$, allocating to
the sole bidder is optimal. This completes the proof of
Theorem~\ref{sosu:main}.
} % End of the Section 3 group.

\section{Universal truthfulness under \texorpdfstring{$c$}{c}-single crossing without SOS}
\label{sec:unrestricted}\label{unres:log-section}

\subsection{An upper bound by sampling a prefix}\label{unres:upper}

In this section we establish a logarithmic welfare approximation under $c$-single crossing alone, using a randomized mechanism that samples a subset of bidders.

\begin{theorem}\label{unres:log-main}
For $c\ge1$, monotone $c$-SC valuations on finite signal spaces
admit a universally truthful, individually rational mechanism with
approximation factor $1+c(H_n-1)\le1+c\ln n$, where $H_n=\sum_{r=1}^n1/r$.
\end{theorem}

\begin{proof}
Fix a signal profile $\mathbf{s}$ and draw a permutation $\pi$ of the $n$ bidders uniformly at random, independently of their reports. For every $r\in[n]$, let $A_r=\{\pi(1),\ldots,\pi(r)\}$ be the set of the first $r$ bidders. Let $M_r$ and $M'_r$ denote the highest and second-highest values in $A_r$, respectively, with $M'_r$ defined for $r\ge2$. If several bidders attain the maximum, then $M_r=M'_r$. All values are evaluated at the full profile $\mathbf{s}$, including the signals outside the prefix.

Conditional on the unordered set $A_r$, each of its $r$ members is equally likely to appear last in the permutation restricted to $A_r$. Removing that bidder gives $A_{r-1}$. If the removed bidder is the unique maximizer, the maximum falls by $M_r-M'_r$; otherwise it is unchanged. In the case of a tie the gap is zero. Thus
\[
\mathbb E[M_r-M_{r-1}\mid A_r]=\frac{M_r-M'_r}{r}\qquad(r\ge2).
\]
Taking expectations on both sides and using linearity of expectation gives
\[
\frac1r\mathbb E[M_r-M'_r]=\mathbb E[M_r]-\mathbb E[M_{r-1}].
\]
Summing over $r=2,\ldots,n$ yields the telescoping identity
\begin{equation}\label{eq:prefix-telescope}
\mathbb E[M_1]+\sum_{r=2}^n\frac1r\mathbb E[M_r-M'_r]
=\operatorname{OPT}(\mathbf{s}).
\end{equation}
This identity suggests a natural approach: design a deterministic monotone rule that extracts a fraction of the gap between the two highest values in a prefix, and randomize over prefix lengths with weights proportional to $1/r$. We show that $c$-SC enables precisely such a rule.

For a fixed prefix $A_r$, give the item to a bidder $w$ minimizing
\[
 L_i=\max_{j\in A_r\setminus\{i\}}v_j(\mathbf{s}^{i0}),
 \qquad \mathbf{s}^{i0}=(0_i,\mathbf{s}_{-i}),
\]
over $i\in A_r$, with fixed tie-breaking. Here $0_i$ is $i$'s minimum signal and an empty maximum is zero. Raising the winner's signal leaves her score unchanged and can only increase the other scores. Thus the rule is monotone.

Write $W_r=v_w(\mathbf{s})$. Every rival of $w$ in the prefix is worth at most $L_w$ when we reset $w$'s signal to $0_w$. By $c$-SC, restoring the signal increases each rival's value by at most $c(v_w(\mathbf{s})-v_w(\mathbf{s}^{w0}))\le cW_r$, using nonnegativity. The same bound holds for $w$ herself, since $v_w(\mathbf{s})=W_r\le L_w+cW_r$. Let $h$ be a bidder attaining $M_r$. Since every other bidder in $A_r$ has value at most $M'_r$, and lowering $h$'s signal cannot increase any bidder's value, we have $L_h\le M'_r$. Therefore, for $r\ge2$,
\[
 M_r\le L_w+cW_r\le L_h+cW_r\le M'_r+cW_r,
\]
where the first inequality follows from the bound on every bidder's value, the second from the choice of $w$ as a minimizer of $L_i$, and the third from $L_h\le M'_r$. Rearranging gives $W_r\ge (M_r-M'_r)/c$.

Having established the welfare guarantee for every prefix length, we now randomize over these lengths. For $r=1$ the rule achieves $W_1=M_1$, whereas for $r\ge2$ it achieves at least $(M_r-M'_r)/c$. To recover the telescoping identity, we assign weight $1$ to the singleton case and weight $c/r$ to every other prefix length. The factor $c$ compensates for the loss in the deterministic welfare guarantee, while $1/r$ arises from the telescoping identity.

Specifically, independently of the permutation, draw a prefix length $R$ according to
\[
\Pr[R=r]=\begin{cases}1/Z,&r=1,\\ c/(rZ),&r=2,\ldots,n,\end{cases}
\qquad Z=1+\sum_{r=2}^n c/r=1+c(H_n-1).
\]
Apply the deterministic rule to $A_R$. For every realization of the permutation and prefix length the rule is monotone. Since both random choices are independent of the reports, universal truthfulness and individual rationality follow from Lemma~\ref{lem:implementation}.

The expected welfare satisfies
\begin{align*}
\mathbb E[W_R]&=\frac1Z\left(\mathbb E[W_1]+\sum_{r=2}^n\frac cr\mathbb E[W_r]\right)\\
&\ge\frac1Z\left(\mathbb E[M_1]+\sum_{r=2}^n\frac1r\mathbb E[M_r-M'_r]\right)\\
&=\frac{\operatorname{OPT}(\mathbf{s})}{Z},
\end{align*}
where the inequality uses the deterministic welfare guarantees and the last equality follows from~\eqref{eq:prefix-telescope}. Thus the approximation factor is $Z=1+c(H_n-1)\le1+c\ln n$.
\end{proof}

The scores require at most $r(r-1)$ value queries. With the draw
fixed, binary search finds $w$'s critical bid in $O(1+\log|S_w|)$
evaluations of the rule, where $S_w$ is her signal set.

The approximation guarantee in Theorem~\ref{unres:log-main} can be slightly improved to $2-1/c+c(H_n-H_2)$ by exploiting a stronger welfare guarantee for the two-bidder case. For $n=2$, this guarantee is tight even for mechanisms that are truthful in expectation. See Corollary~\ref{unres:pair} in Appendix~\ref{app:improved-log}.

\subsection{A lower bound for every fixed \texorpdfstring{$c>1$}{c greater than one}}
\label{unres:lower-section}

In this section we establish a lower bound of $\Omega((c-1)\log\log n)$ on the approximation factor of universally truthful mechanisms under $c$-SC, for every fixed $c>1$.

\begin{theorem}\label{unres:lower}
For each fixed $c>1$ and all sufficiently large $n$, there is an
$n$-bidder $c$-SC instance on which every universally truthful mechanism
has approximation factor $\Omega((c-1)\log\log n)$.
\end{theorem}

\paragraph{Proof sketch.}
We use Yao's principle. For a large auxiliary integer $m$, we construct a distribution over signal profiles of a single instance with $n_m$ bidders, where $\log\log n_m=\Theta(m)$. Every profile in the support has optimal welfare at least $(c-1)m$, but every deterministic monotone rule has expected welfare bounded by a constant.

The proof consists of four main components.

\emph{The tree and the random process.} All bidders are initially located at the leaves of a rooted tree. A randomized process, proceeding from the leaves upward, determines which bidders advance toward the root and which stop at each node. At every nonroot node, exactly one bidder advances to the parent, while all remaining bidders stop at the node. Eventually, a single bidder reaches the root. Our goal is to construct valuations under which bidders who advance further toward the root have higher values, while ensuring that any deterministic monotone allocation rule has only a small probability of allocating the item to a bidder who has advanced beyond her initial leaf.

\emph{The signals and the message construction.} Each bidder's signal consists of two components: the depth at which she stops and a message assigned to her when she stops. Signals are ordered lexicographically, with smaller depths corresponding to smaller signals. This creates a challenge: we wish to associate high values with bidders who reach small depths, yet valuations must be nondecreasing in bidders' signals. We overcome this difficulty by encoding information about the advancing bidder in the messages of the bidders who remain behind. These messages must satisfy two seemingly conflicting requirements. First, they must contain enough information to identify the advancing bidder through appropriate comparisons. Second, they must allow for sufficiently many pairs of outcomes in which different bidders advance, but the messages of all bidders who remain in both outcomes are identical. We refer to such pairs as exchanges. A central ingredient of our proof is a combinatorial lemma establishing the existence of a message assignment satisfying both requirements.

\emph{The limitation of monotone allocation rules.} The exchange property allows us to construct pairs of generated signal profiles that differ only in the signals of two bidders: one bidder advances in the first profile and the other advances in the second. Since advancing corresponds to receiving a smaller signal, monotonicity prevents a deterministic allocation rule from selecting the advancing bidder at both profiles. By ensuring that such exchanges are sufficiently abundant, we show that every deterministic monotone allocation rule has only a small probability of selecting a bidder who advances beyond her initial leaf.

\emph{The valuation construction.} Finally, we exploit the information encoded in the messages to construct the valuation functions. In particular, we construct certificates that identify whether a bidder has advanced above a given node using only the signals of other bidders. Each active certificate contributes an additional amount to the bidder's value. This allows us to assign a high value to the bidder reaching the root without violating monotonicity in her own signal. Ensuring $c$-single crossing requires additional care: whenever an increase in one bidder's signal activates a certificate for another bidder, the reporting bidder's own value must increase sufficiently. We address this by introducing a binary base component into the valuations and exploiting a structural property of the certificates. The resulting construction guarantees that every generated profile contains a high-value bidder, while every deterministic monotone allocation rule almost always selects a low-value bidder or leaves the item unallocated. Applying Yao's principle then yields the desired lower bound for universally truthful mechanisms.

We now give the formal proof.

\begin{proof}
\mbox{}\par
\paragraph{The incentive conflict underlying the construction.}
Consider two signal profiles $\mathbf{x}$ and $\mathbf{z}$ that differ only in the signals of bidders $i$ and $j$, with $x_i<z_i$ and $x_j>z_j$. A deterministic monotone allocation rule cannot allocate to $i$ at $\mathbf{x}$ and to $j$ at $\mathbf{z}$: at their coordinatewise maximum, both bidders would have to win by monotonicity (Figure~\ref{fig:unres-conflict}). Our construction will have valuations that are strictly increasing in each bidder's own signal. By Lemma~\ref{lem:necessary-monotonicity}, this ensures that every deterministic truthful allocation rule is monotone.

\begin{figure}[htb]
\centering
\begin{tikzpicture}[>=stealth, every node/.style={font=\small}]
\node[draw,rounded corners,align=center] (a) at (-3,0) {$\mathbf{x}$: $(x_i,x_j)$\\ $i$ wins};
\node[draw,rounded corners,align=center] (b) at (3,0) {$\mathbf{z}$: $(z_i,z_j)$\\ $j$ wins};
\node[draw,rounded corners,align=center] (t) at (0,2) {$(z_i,x_j)$\\ both must win};
\draw[->,thick] (a) -- node[above left] {$i$ raises her signal} (t);
\draw[->,thick] (b) -- node[above right] {$j$ raises her signal} (t);
\end{tikzpicture}
\caption{Two allocations that cannot coexist in a deterministic monotone rule. All other signals are fixed.}
\label{fig:unres-conflict}
\end{figure}
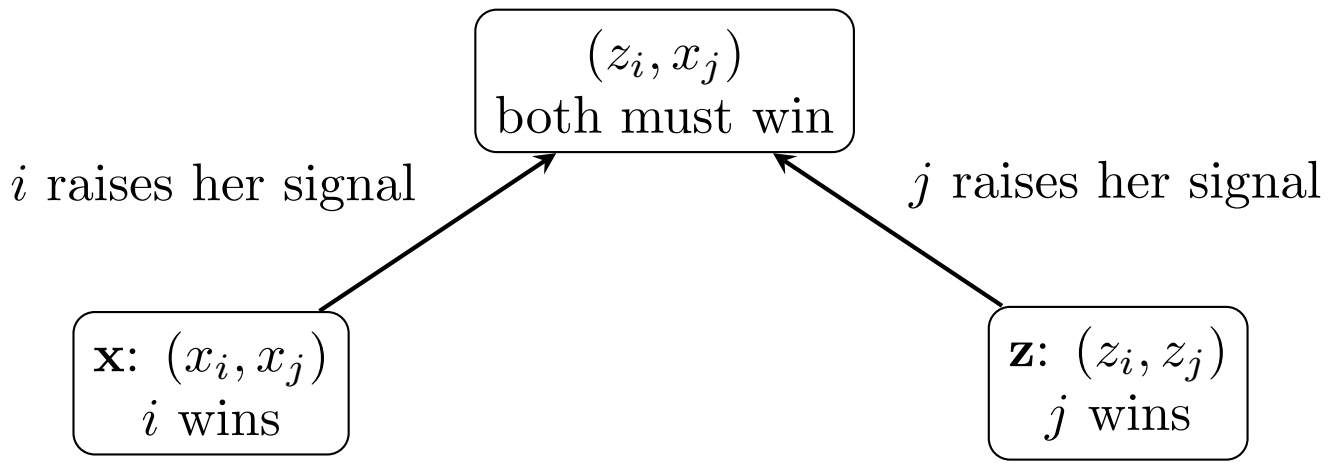

Our goal is to generate many such conflicts among profiles in which different bidders have high values. We first describe the random process generating the profiles, then show how to assign values that satisfy $c$-SC on the entire signal space.

\paragraph{The tree and the random process.}
Consider a rooted tree of depth $L=2m+1$, with the root at depth zero. The root has exactly one child. Each internal nonroot node at depth $r$ has $B_r+1$ children, and each leaf initially contains $B_L+1$ bidders. The parameters $B_1,\ldots,B_L$ will be specified later. All internal nodes are initially empty. There are $\prod_{r=1}^{L-1}(B_r+1)$ leaves, so the total number of bidders is $n_m=\prod_{r=1}^L(B_r+1)$.

At each nonroot node, one bidder advances to its parent and all others stop. The process runs from the bottom upwards. Thus, when a node at depth $r$ is processed, it contains exactly $B_r+1$ bidders: its initial bidders if it is a leaf, or one arrival from each child otherwise. The root keeps its sole arrival. A bidder's signal records her stopping depth and a message assigned to her at the node where she stops, ordered lexicographically (smaller depths correspond to smaller signals). Thus, if two bidders exchange stopping nodes at consecutive depths, with all other reports fixed, allocating to the bidder who advances in both outcomes would create exactly the conflict described above.

We will make the bidder reaching the root valuable and show that the probability of allocating to any bidder who advances is small. To construct the valuations, however, we need the reports of bidders who stop at a node to encode information about the bidder who advances. The messages must therefore serve two purposes: they must allow us to compare departing identities when the messages increase, yet preserve sufficiently many exchanges in which all other reports remain unchanged.

\begin{figure}[htb]
\centering
\begin{tikzpicture}[x=.43cm,y=1.05cm,every node/.style={font=\small}]
\fill[blue!75!black] (11.5,1) circle (2.6pt);\node[right] at (12,1) {root};
\draw[gray] (11.5,1)--(11.5,0);\fill[gray] (11.5,0) circle (2pt);
\foreach \x in {5.5,17.5}{\draw[gray] (11.5,0)--(\x,-1);\fill[gray] (\x,-1) circle (2pt);\foreach \d in {-4,0,4}{\draw[gray] (\x,-1)--({\x+\d},-2);\fill[gray] ({\x+\d},-2) circle (2pt);\foreach \e in {-1.5,-.5,.5,1.5}{\draw[green!50!black] ({\x+\d},-2)--({\x+\d+\e},-3);\fill[green!50!black] ({\x+\d+\e},-3) circle (1.6pt);}}}
\foreach \y/\d in {0/1,-1/2,-2/3}{\node[right] at (24,\y) {depth \d};}\node[right] at (24,-3) {bidders};
\end{tikzpicture}
\caption{Schematic tree for $m=1$, $L=3$, and illustrative parameters $B_1=1$, $B_2=2$, $B_3=3$. There are 24 initial bidders (green nodes); the actual branching factors are much larger.}
\end{figure}
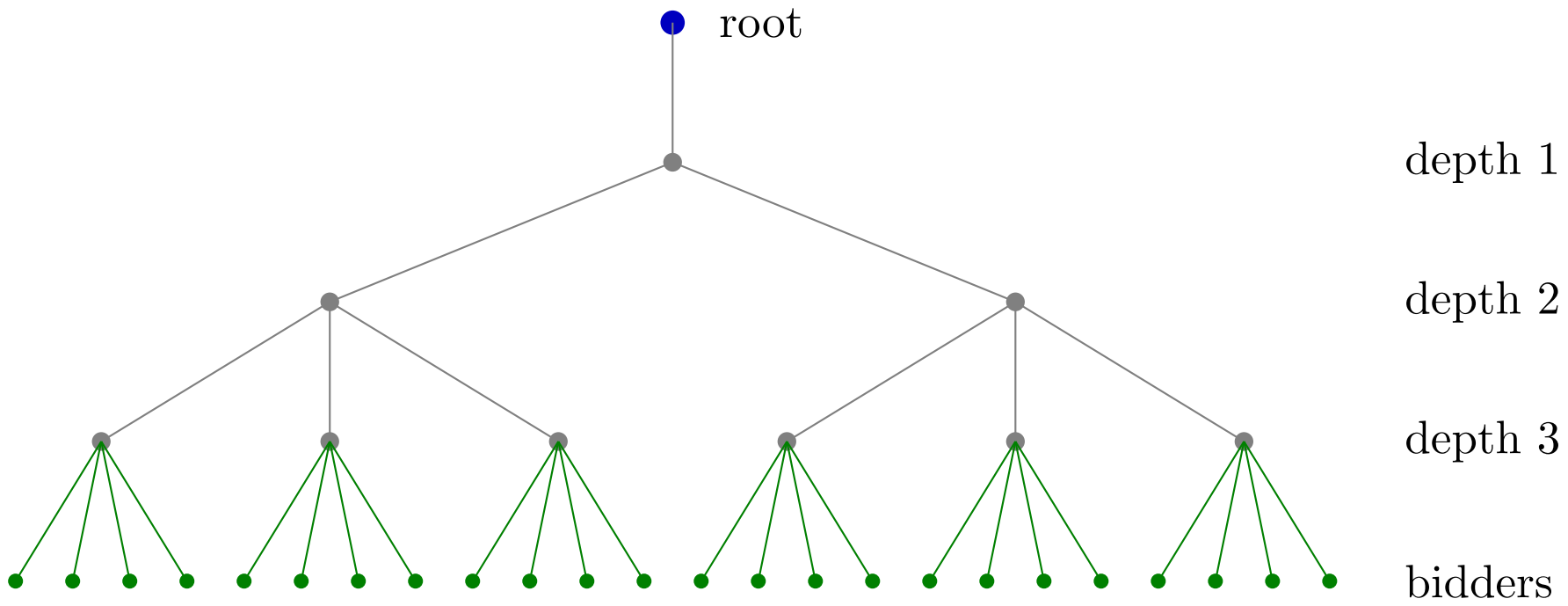

\paragraph{A purely combinatorial lemma.}
Recall that when a nonroot node at depth $r$ is processed, it contains exactly $B_r+1$ bidders. To describe the local experiment at such a node, we formulate a standalone combinatorial lemma, using $B$ in place of $B_r$. Consider $B+1$ occupied positions, one per child at an internal node, or one per initial bidder at a leaf. Each position holds a bidder with an integer label in $[D]$, where $D$ is the size of the label universe. A label is an identifier, not a signal. One of the first $B$ positions is selected uniformly to be emptied, meaning that its bidder advances. The last position always stays occupied. Each remaining position receives a message from an ordered alphabet; these messages will later become part of the bidders' signals.

The following purely combinatorial lemma, independent of valuations and incentive constraints, supplies the required experiment. Its comparison property will allow us to identify a departing bidder from two consecutive nodes' messages; its exchange property will bound the probability that a monotone rule selects a bidder who advances. We defer its proof to Section~\ref{unres:count}.

\begin{lemma}\label{unres:game}
Let $B$ be sufficiently large, $D\ge B$, and
$\log_2 D\le(\log_2 B)^{4/3}$. For $B+1$ positions with bidder labels in $[D]$, there exists a randomized experiment that empties a uniformly random position among the first $B$, independently of the input labels, and assigns messages to the remaining positions from an ordered alphabet of size $D^{O(1)}$. The messages are determined solely by the departing label and the random choices of the experiment. The experiment satisfies the following two properties:
\begin{enumerate}
\item \emph{Comparison.} For a fixed empty position, if all messages
weakly increase between two outcomes, then the departing label
strictly increases or both the label and all messages are unchanged.
\item \emph{Exchange.} Fix the input labels. Call two outcomes
adjacent if their empty positions differ and their messages agree
at every position occupied in both. Any set containing no adjacent
pair has probability at most $B^{-1/16}$.
\end{enumerate}
\end{lemma}

\paragraph{Illustrating the two properties.}
The entries in the following arrays are messages, not bidder labels. In the comparison example the empty position is fixed; in the exchange example the input labels are fixed, and the empty position changes. The numbers are schematic, not outputs of the construction.
\begin{center}
\begin{tabular}{c|cccc|c}
 &1&2&3&4&departing label\\\hline
Comparison, first &5&$\varnothing$&8&3&25\\
Comparison, second &6&$\varnothing$&8&4&30\\\hline
Exchange, first &5&$\varnothing$&8&3&25\\
Exchange, second &$\varnothing$&7&8&3&12
\end{tabular}
\end{center}
In the first pair, comparison requires a strict increase in the departing label. In the second pair, positions 3 and 4 agree, so the outcomes are adjacent. For fixed input labels, the exchange property bounds the probability mass of any independent set in this adjacency graph.

\paragraph{Generating the signal profiles.}
We now specify the numerical values of the tree parameters and apply the lemma independently at each nonroot node. We choose branching factors that grow rapidly enough to compensate for the number of nodes in the union bound below, while ensuring that the lemma applies even at the smallest branching factor. Set $\log_2 B_r=64^{3L+r}$ for $r=1,\ldots,L$. We use $D=n_m$ at every node; the lemma applies since $\log_2 n_m\le4\cdot64^{4L}\le(\log_2 B_1)^{4/3}$.

At odd depths use bidder $i$'s index $i$ as her label; at even depths use the reverse index $n_m+1-i$. We explain the reason for alternating the order below. Fix an order of the incoming positions at each nonroot node in advance. At each nonroot node, independently draw the random choices of the experiment. The incoming labels, unlike these random choices, depend on the experiments below the node. Starting at depth $L$ and proceeding upwards, run the experiment at each node, forwarding the bidder at the empty position and assigning messages to those who stop. The root bidder receives a fixed message. The resulting signal of each bidder is the pair consisting of her stopping depth and her message, ordered lexicographically. We call the profiles arising from this experiment \emph{generated profiles}, and denote their set by $X$. Write $\mathcal S$ for the full product signal space. Each bidder's signal set consists of her possible reports across these profiles. Since her depth determines her stopping node along her path, she has at most $1+L n_m^{O(1)}=n_m^{O(1)}$ signals.

The experiment defines a distribution over generated profiles, which we use to establish the welfare lower bound. The valuations, however, will be defined on the entire product of the bidders' signal sets, not just on generated profiles.

\paragraph{Bounding the probability of allocating to a bidder who advances.}
We first use the exchange property to bound the probability of selecting a bidder who advances, without yet specifying the valuations.
Fix a deterministic monotone rule. For a node $v$ at depth $r$,
consider the event that its departing bidder stops at the parent
and wins. Fix all random choices elsewhere by position. This fixes
the bidders entering $v$. If the parent forwards the arrival from
$v$, the event is impossible. Otherwise changing her identity
leaves the parent's messages unchanged, as they use only the label
of the bidder the parent forwards. Nothing farther up changes either.
If the parent is the root it simply keeps the arrival.

Thus adjacent outcomes at $v$ exchange two bidders between $v$ and
its parent, fixing every other report. By the opening observation
the event contains no adjacent pair. Its probability is at most
$B_r^{-1/16}$. Any winner who moved up has a last move. Summing
over its possible starting nodes bounds the probability of such a
winner by
\[
   \sum_{r=1}^L N_r B_r^{-1/16},\qquad N_r=\prod_{s<r}(B_s+1).
\]
Here $N_r$ counts the nodes at depth $r$, with $N_1=1$. The geometric growth of the branching factors gives
\[
\log_2 N_r\le (r-1)+\sum_{s<r}64^{3L+s}\le \tfrac1{32}\log_2 B_r.
\]
Indeed, the geometric sum is less than $(\log_2 B_r)/63$, and the remaining $r-1$ is smaller than the difference between the two bounds. Thus the probability is at most
\[
\sum_{r=1}^L B_r^{-1/32}\le L B_1^{-1/32}=: \varepsilon_m.
\]
The last inequality uses $B_r\ge B_1$. In particular $m\varepsilon_m=o(1)$. This bound is independent of the valuations.

\paragraph{Identifying a departing bidder using two consecutive nodes.}
We now need a way to give a bidder value for advancing without using her own report. Let $T_v$ be the bidders initially placed in the subtree rooted at $v$. For bidder $i$, write $u_0,\ldots,u_L$ for her fixed path from root to initial leaf. For odd $r\in\mathcal R:=\{1,3,\ldots,2m-1\}$ define
\[
E_{i,r}=T_{u_r}\setminus T_{u_{r+2}}.
\]
These are the bidders in the subtrees branching off her path at $u_r$ or $u_{r+1}$ (Figure~\ref{fig:unres-signs}). In particular $i\notin E_{i,r}$. The sets are pairwise disjoint for fixed $i$: if $r<t$ are odd, then $t\ge r+2$, so $E_{i,t}\subseteq T_{u_t}\subseteq T_{u_{r+2}}$, which $E_{i,r}$ excludes. This explains why we use alternating depths: each certificate inspects two levels, but a given rival participates in at most one certificate for $i$.

\begin{figure}[htb]
\centering
\begin{tikzpicture}[x=.43cm,y=1.25cm,every node/.style={font=\small}]
\fill[green!10,rounded corners] (-.6,-3.2) rectangle (11.6,-.8);
\fill[green!10,rounded corners] (11.7,-3.2) rectangle (15.6,-1.8);
\fill[green!10,rounded corners] (19.7,-3.2) rectangle (23.6,-1.8);
\filldraw[fill=gray!12,draw=gray,dashed,rounded corners] (15.7,-3.2) rectangle (19.6,-1.8);
\draw[green!50!black] (11.5,0)--(5.5,-1);
\draw[blue!75!black,thick] (11.5,0)--(17.5,-1)--(17.5,-2)--(18,-3);
\foreach \x in {1.5,5.5,9.5}{\draw[green!50!black] (5.5,-1)--(\x,-2);}
\foreach \x in {13.5,21.5}{\draw[green!50!black] (17.5,-1)--(\x,-2);}
\foreach \x in {1.5,5.5,9.5,13.5,21.5}{\fill[green!50!black] (\x,-2) circle (2pt);\foreach \d in {-1.5,-.5,.5,1.5}{\draw[green!50!black] (\x,-2)--({\x+\d},-3);\fill[green!50!black] ({\x+\d},-3) circle (1.6pt);}}
\foreach \d in {-1.5,-.5,1.5}{\draw[gray] (17.5,-2)--({17.5+\d},-3);\fill[gray] ({17.5+\d},-3) circle (1.6pt);}
\fill[green!50!black] (5.5,-1) circle (2pt);
\foreach \x/\y/\lab in {11.5/0/r,17.5/-1/{r+1},17.5/-2/{r+2}}{\fill[blue!75!black] (\x,\y) circle (2.6pt);\node[anchor=south west,inner sep=2pt] at ({\x+.25},\y) {$u_{\lab}$};}
\fill[blue!75!black] (18,-3) circle (2.6pt);\node[below] at (18,-3.15) {$i$};
\node[green!50!black] at (7.5,-3.55) {$E_{i,r}$};\node[green!50!black] at (21.5,-3.55) {$E_{i,r}$};
\end{tikzpicture}
\caption{The green subtrees form $E_{i,r}$; the gray subtree $T_{u_{r+2}}$ is excluded. The blue path leads to bidder $i$'s initial leaf (the final level is schematic). Branching factors are identical within each depth and increase with depth; the displayed factors are illustrative.}
\label{fig:unres-signs}
\end{figure}
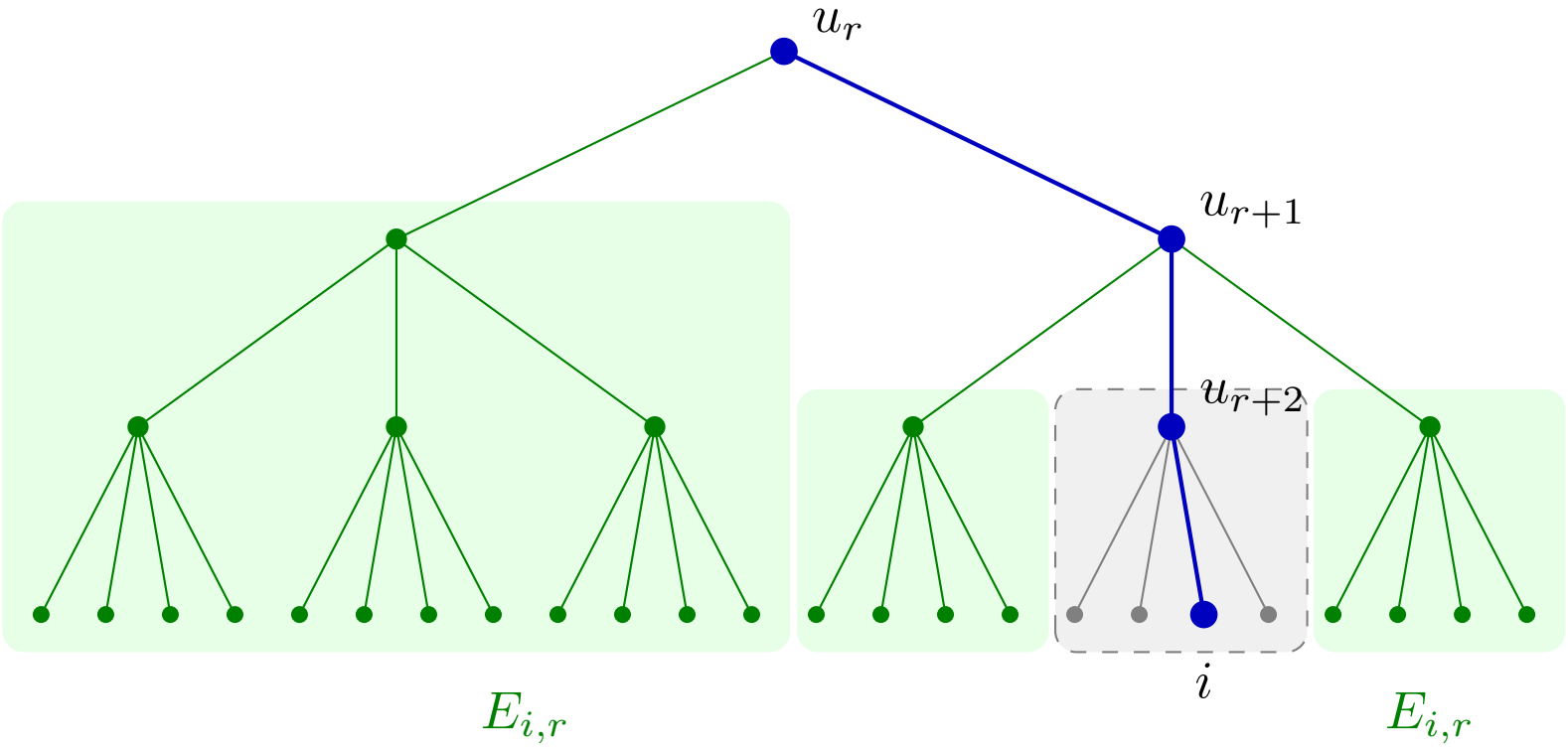

The following claim shows that these other bidders' signals identify advancement, and cannot weakly increase with at least one strict increase across generated profiles certifying advancement. Both facts are needed for $c$-SC.

\emph{Claim.} If $i$ finishes above $u_r$ at $\mathbf x\in X$ and $\mathbf z\in X$ satisfies $\mathbf z_E\ge\mathbf x_E$ for $E=E_{i,r}$, then $i$ still finishes above $u_r$ and $\mathbf z_E=\mathbf x_E$.

First consider depths. At $\mathbf x$ all bidders in $E$ stop at depth at least $r$; those in the branches off $u_{r+1}$ stop at depth at least $r+1$. No such bidder can move to a smaller depth at $\mathbf z$. Therefore the departure from $u_{r+1}$ must come from $T_{u_{r+2}}$: a bidder from another child would otherwise have stopped at depth at least $r+1$ at $\mathbf x$ and now stop above it. Likewise the departure from $u_r$ must come from $T_{u_{r+2}}$ (a bidder in $E$ cannot stop above $u_r$). Thus the arrival from the excluded subtree passes straight through both nodes. The bidders in $E$ occupy exactly the same stopping region at both profiles. Every node keeps a fixed number of bidders, so the sum of their stopping depths is fixed. Since none of their depths decreases, none increases. Each bidder's stopping node is consequently fixed along her path.

Next consider messages. Let $h$ be the bidder passing both nodes at $\mathbf z$. At both nodes the empty position is unchanged, and every occupied position has a weakly increased message. At odd depth $r$, comparison gives $h\ge i$; at even depth $r+1$, it gives $n_m+1-h\ge n_m+1-i$, or $h\le i$. Hence $h=i$. For example, if $n_m=100$ and $i=17$, the two departing labels are 17 and 84; increasing both is impossible unless both remain unchanged. Comparison then fixes every message at these two nodes. At any other node in the region, the departing bidder belongs to $E$ and is uniquely identified by the fixed stopping depths: she is the only bidder from that subtree stopping above the node. Its empty position is therefore fixed, and comparison fixes all its messages as well. This proves the claim.

\paragraph{Certificates and base values.}
For $r\in\mathcal R$, let $P_{i,r}(\mathbf s)$ be one if there exists $\mathbf x\in X$ at which $i$ stops above $u_r$ and $\mathbf x_{E_{i,r}}\le\mathbf s_{E_{i,r}}$, and zero otherwise. This function is monotone and does not depend on $i$'s own signal. At generated profiles the claim implies that it equals one exactly when $i$ stops above $u_r$. We call an index pair $(i,r)$ with $P_{i,r}=1$ an active certificate.

We would like to give bidder $i$ an increment $c-1$ for each active certificate. However, increasing another bidder's signal might activate a certificate without increasing that bidder's own value. To address this, define $b_j(\mathbf s)=1$ if $j\in E_{i,r}$ for at least one active certificate, and zero otherwise. We use a binary rather than additive base value so that even bidders participating in many certificates have base value at most one. Define
\[
\widehat v_j(\mathbf s)=b_j(\mathbf s)+(c-1)\sum_{r\in\mathcal R}P_{j,r}(\mathbf s).
\]
Both components are nonnegative and monotone. A difficulty remains: if $b_j$ is already one, activating another certificate might not increase it. We resolve this by initially restricting the valuations to the downward closure
\[
\mathcal D=\{\mathbf s\in\mathcal S:\exists\mathbf z\in X,\ \mathbf s\le\mathbf z\}.
\]
Suppose $(i,r)$ is active at $\mathbf s\in\mathcal D$, with witness $\mathbf x$. For every generated profile $\mathbf z\ge\mathbf s$, we have
\[
\mathbf x_E\le\mathbf s_E\le\mathbf z_E,\qquad E=E_{i,r}.
\]
The claim forces $\mathbf z_E=\mathbf x_E$, so equality holds throughout. If a member $j\in E$ strictly raises her signal to a profile $\mathbf t\in\mathcal D$, choose a generated profile $\mathbf z'\ge\mathbf t$. It also dominates $\mathbf s$, so the preceding equality gives $z'_j=s_j$, contradicting $z'_j\ge t_j>s_j$. Thus no member of an active certificate can strictly increase her signal within $\mathcal D$. In particular, any bidder who can do so has base value zero before the increase.

\paragraph{Single crossing within the downward closure.}
Consider a strict increase in bidder $j$'s signal from $\mathbf s$ to $\mathbf t$, both in $\mathcal D$. For each rival $i$, the base value increases by at most one. Since the sets $E_{i,r}$ are disjoint, $j$ can activate at most one new certificate for $i$, giving a total increase at most $1+(c-1)=c$. If any rival's value increases, some new certificate must have been activated; its set must contain $j$, the only bidder whose signal changed. Hence $b_j(\mathbf t)=1$. By the preceding observation $b_j(\mathbf s)=0$, so $j$ gains at least one. This proves $c$-SC. If no rival gains, the inequality follows from monotonicity.

\paragraph{Extending to the full signal space.}
All values within $\mathcal D$ are bounded by $M=1+(c-1)m$. Outside $\mathcal D$ we assign every bidder a common constant $K$. When a signal increase crosses the boundary, the largest possible gain is $K$ and the smallest is $K-M$. We therefore choose $K=cM/(c-1)$, so $K=c(K-M)$. This gives
\[
v_i^0(\mathbf s)=\begin{cases}\widehat v_i(\mathbf s)&\mathbf s\in\mathcal D,\\K&\mathbf s\notin\mathcal D.\end{cases}
\]
Monotonicity holds because $K\ge M$ and an increase cannot enter a downward closed set from outside. For $c$-SC, increases within $\mathcal D$ were handled above; increases entirely outside change nothing. When bidder $j$ crosses the boundary, every rival gains at most $K=c(K-M)$, while $j$ gains at least $K-M$. Finally add a strictly increasing function of each bidder's own signal taking values in $[0,1/4]$. This makes own values strictly increasing, preserves monotonicity, and only strengthens $c$-SC, since a rival's added term is unchanged when $j$ raises her signal.

\paragraph{Welfare and conclusion.}
At every generated profile the root bidder has all $m$ certificates active, so $\operatorname{OPT}\ge(c-1)m$. A leaf bidder has no active certificate of her own and value at most $5/4$, including the perturbation. Every bidder has value at most $5/4+(c-1)m$. For any deterministic monotone rule let $p_A$ be the probability of selecting a nonleaf bidder. We proved $p_A\le\varepsilon_m$. Its expected welfare (including zero for no allocation) is at most
\[
(1-p_A)\tfrac54+p_A(\tfrac54+(c-1)m)
\le\tfrac54+\varepsilon_m(c-1)m\le2
\]
for sufficiently large $m$ and fixed $c$. By Yao's principle, averaging over the deterministic draws of a universally truthful mechanism gives the same bound. Thus some generated profile has expected welfare at most two and optimum at least $(c-1)m$.

Finally $64^{4L}\le\log_2 n_m\le4\cdot64^{4L}$, so $24L\le\log_2\log_2 n_m\le24L+2$. Since $L=2m+1$, the approximation lower bound is $\Omega((c-1)\log\log n_m)$. For $n_m\le n<n_{m+1}$, pad with zero-valued bidders with singleton signals. Their own strict monotonicity is vacuous, and they cannot improve welfare. Consecutive values of $\log\log n_m$ differ by a bounded constant, so the bound holds for all sufficiently large $n$. Each signal space is polynomial in $n$, hence a signal needs only $O(\log n)$ bits.
\end{proof}

% The lower bound concerns guarantees that are independent of the size of the signal space. The number of signal levels in the construction is allowed to grow with $n$; thus the theorem does not rule out approximation guarantees that depend on $c$ and the number of signal levels per bidder but are independent of $n$.

\subsection{Proof of the exchange lemma}\label{unres:count}

Recall that Lemma~\ref{unres:game} describes the local experiment at a single nonroot node. It is a standalone combinatorial result, independent of the tree, valuations, and incentives. We applied it repeatedly with parameters determined by depth. The comparison property requires information about the departing label, while exchange requires that different departures can leave common messages unchanged. Giving every remaining bidder the departing label destroys exchange for distinct labels; constant messages fail comparison across different departing labels. We distribute the information across the messages instead. The construction encodes the departing label digit by digit, using the last position to enforce a sum constraint. We first verify comparison and then choose the offsets in these constraints to ensure the exchange property.

\paragraph{Proof sketch.}
We encode the departing label one digit at a time. At each step, random digits at the ordinary positions and a computed integer at the last position have a prescribed sum. This makes comparison immediate at the first changed digit. For exchange, we view partial outcomes as vertices of a graph, with edges between outcomes that agree wherever both positions are occupied. Adding a digit may destroy edges. We choose history-dependent offsets to preserve enough edges in every large vertex set, using a quadratic measure of edge deficit. A grouping argument reduces the next deficit to sampled subgraphs of the old graph; a sampling estimate and a union bound then allow a single choice of offsets for every input labeling.

\paragraph{The messages.}
Set $q=\lfloor B^{1/8}\rfloor$ and $k=\lceil\log_q D\rceil
=O((\ln B)^{1/3})$. Write each label minus one in $k$ base-$q$
digits, most significant first. Choose the empty position $p$
uniformly in $[B]$. At each step $t$ draw independent uniform
digits $x_{jt}$ at the other positions in $[B]$. Position $B+1$
reports the integer $y_t$ satisfying
\begin{equation}\label{unres:sum}
      y_t+\sum_{j\in[B]\setminus\{p\}}x_{jt}=\phi_t(h)+d_t(\ell),
\end{equation}
where $d_t(\ell)$ is the departing label's digit, $h$ records $p$
and all earlier $x$'s, and the offsets $\phi_t(h)$ are digits
fixed in advance. The messages are ordered lexicographically. The number of digits satisfies $k=O((\log B)^{1/3})$ because $\log q=\Theta(\log B)$ and $\log D=O((\log B)^{4/3})$. Here $\ell$ is the label at the empty position $p$, and $d_t(\ell)$ is its $t$th digit. The base $q$ balances the number of steps against the loss of edges at each step. For illustration, with $B=4$, $q=10$, empty position 2, offset 4 and label digit 7, the ordinary digits could be 3, 6, 1. The last position then receives $y_t=4+7-(3+6+1)=1$.
\begin{center}
\begin{tikzpicture}[every node/.style={font=\small}]
\foreach \j/\v in {1/3,2/$\varnothing$,3/6,4/1,5/1}{\node[draw,minimum width=1cm,minimum height=.65cm] at (1.25*\j,0) {\v};\node at (1.25*\j,.65) {Pos. \j};}
\node at (3.75,-.8) {$3+6+1+1=4+7$};
\end{tikzpicture}
\end{center}
The last entry need not be a base-$q$ digit and may be negative. The offsets depend on the empty position and previous random digits, not on the input labels. They are fixed in advance. 
Even the last position has at most $((B+2)q)^k=D^{O(1)}$ messages.

For fixed $p$, equal messages determine equal labels: the earlier random digits determine the offset at each step, and the sum then determines the label digit. If messages
weakly increase, at the first changed step the earlier label digits
and current offset agree. No entry at that step can decrease, so
the sum, and hence the label, strictly increases.

\paragraph{Counting exchanges.}
Fix an input labeling. At step zero, the only random choice is the empty position, and every pair of distinct choices is adjacent. At later steps the graph records which exchanges remain possible. We need to control independent sets, not merely the total number of edges: a graph with many edges could still contain a large independent set. The following deficit measures the shortfall in induced edges relative to a target density, allowing fractional vertex weights as well as indicators.
Let $A$ be the adjacency matrix on the $M=Bq^{t(B-1)}$
equiprobable histories through digit $t$, for fixed labels.
Degrees are at most $B$. Specifying a neighbor's empty position
leaves one unknown message, determined digit by digit from the
common $y$'s by~\eqref{unres:sum}. With $J$ the all-ones matrix, set
\[
    H=\frac{B}{3^t M}J-A,\qquad Q_t=\frac1M\max_{0\le x\le1} x^\top Hx .
\]
For an indicator $x$ of a vertex set $U$, $x^\top Ax=2|E(U)|$, while $x^\top Jx=|U|^2$. Thus the quadratic form measures the deficit relative to the target density $B/(3^t M)$.
Initially the graph is complete, so $H=I$ and $Q_0=1$.
An independent set of density $\rho$ gives
$Q_t\ge B\rho^2/3^t$. Thus it suffices to achieve
$Q_{t+1}\le3Q_t+O(q^2\sqrt B)$ for every labeling.
Indeed, $3^k=B^{o(1)}$ then gives $Q_k\le B^{3/4+o(1)}$
and $\rho\le B^{-1/8+o(1)}\le B^{-1/16}$.

\paragraph{Adding one digit.}
We relate the graph after one more digit to overlapping groups of extensions of the old graph. A group fixes a full vector of ordinary digits (including a hypothetical digit at the empty position) and a common sum parameter. Old adjacent vertices in the same group remain adjacent because all their common new messages agree. The hypothetical digit is only a counting device, not a message sent to the departing bidder.
For every vector $\xi$ of $B$ digits and integer $0\le u<3q$,
group the old histories $h$ satisfying
$\xi_p+\phi_{t+1}(h)+d_{t+1}(\ell)=u$. Extend each using $\xi$
outside its empty position $p$. Within this group
$y_{t+1}=u-\sum_j\xi_j$, so all old edges survive.
Each new vertex appears in $q$ groups, one per missing digit.
Each edge appears once, since its endpoints together determine
$\xi$ and their common $y_{t+1}$ determines $u$.

Give the $M'=Mq^{B-1}$ new vertices weights $x\in[0,1]^{M'}$.
Let $\eta_g$ indicate the old histories in group $g$, and
$s_g$ be the total weight of their extensions. There are $3q^{B+1}$ groups, including empty groups, and each new vertex belongs to exactly $q$ groups. Hence $\sum_g s_g=q\sum_v x_v$. Applying Cauchy--Schwarz to the group weights and the all-ones vector yields
\begin{equation}\label{unres:group-cs}
\begin{aligned}
\sum_g s_g^2 &\ge \frac{(\sum_g s_g)^2}{3q^{B+1}}
=\frac{(q\sum_v x_v)^2}{3q^{B+1}}\\
&=\frac{(\sum_v x_v)^2}{3q^{B-1}}
=\frac{M(\sum_v x_v)^2}{3M'},
\end{aligned}
\end{equation}
where the last equality uses $M'=Mq^{B-1}$. For each group, restrict the new weights to its old histories, obtaining a vector $z_g$ with $0\le z_g\le\eta_g$ and sum $s_g$. The adjacency quadratic forms sum to the new adjacency quadratic form, since every new edge occurs once. Inequality~\eqref{unres:group-cs} ensures that the sum of the target-density terms is at least the new target-density term. Consequently,
\begin{equation}\label{unres:groups}
        M'Q_{t+1}\le\sum_g\max_{0\le z\le\eta_g}z^\top Hz .
\end{equation}

\paragraph{Sampling.}
The grouping inequality reduces the task to controlling the deficit on each sampled set of old histories. We choose offsets randomly for this purpose, then fix a successful choice. The following estimate bounds the expected maximum deficit even when the vertex weights are chosen after observing the sampled set.
Choose the next offset independently and uniformly for each history.
A fixed group specifies at most one offset per history, so its
indicator $\eta$ has independent entries with means at most $r=1/q$.
We claim
\[
      \mathbb E[\max_{0\le z\le\eta}z^\top Hz]
                \le r^2 M Q_t+O(M\sqrt B).
\]
For any $0\le z\le\eta$, choose $y\in[0,1]^M$ maximizing $(z+ry)^\top H(z+ry)$
and put $w=z+ry$. By the sign of the derivative $2r(Hw)_i$,
$y_i=1$ if $(Hw)_i>0$ and $y_i=0$ if $(Hw)_i<0$. Thus
\[
       z^\top Hz-r^2 M Q_t\le(z-ry)^\top Hw
             \le \sum_i(\eta_i-r)\big[(Hw)_i\big]_+,\qquad [a]_+=\max\{a,0\}.
\]
Maximize over $0\le w\le2$. In expectation we may replace the
coefficients by independent fair signs $\sigma_i$ for an upper bound,
since the maximum is increasing and convex in each coefficient,
which lies in $[-1,1]$ with nonpositive mean. We may then remove
the positive parts one at a time. Indeed, writing $a(w)=(Hw)_i$
and $F(w)$ for the other terms, twice the expected maximum over the sign $\sigma_i$
is $\max_{w,w'}\{F(w)+F(w')+|a(w)_+-a(w')_+|\}$, which can only
increase on dropping the positive parts. Hence the expected maximum
is at most
\[
   \mathbb E[\max_{0\le w\le2}\sigma^\top Hw]
     \le 2\sum_i\sqrt{\mathbb E[(H\sigma)_i^2]}
     = 2\sum_i\sqrt{\sum_j H_{ij}^2}=O(M\sqrt B)
\]
by the degree bound and $M\ge B$.

For $t=0$ the sampling bound holds deterministically since $H=I$ and the sampled maximum is at most $B=M$, which is absorbed by the error term.
For $t\ge1$, changing one selection changes the sampled maximum by at most
$2\max_i\sum_j |H_{ij}|\le4B$, so an excess of $M\sqrt B$ above
its mean has probability at most $e^{-M/(32B)}$ by bounded
differences.\footnote{For completeness, expose the $M$ selections one by one. Each
change in the conditional expectation has conditional mean zero and
absolute value at most $4B$. Its conditional exponential moment at
$\lambda>0$ is at most $\cosh(4B\lambda)\le e^{8B^2\lambda^2}$
by convexity. Iterating and applying Markov's inequality with
$\lambda=1/(16B^{3/2})$ gives the stated tail.}
As $M\ge B2^{B-1}$, a union bound over $3q^{B+1}$ groups and
$D^{B+1}$ labelings lets us fix the offsets so every maximum is
at most $MQ_t/q^2+O(M\sqrt B)$. By~\eqref{unres:groups},
$Q_{t+1}\le 3q^2(Q_t/q^2+O(\sqrt B))=3Q_t+O(q^2\sqrt B)$.

\paragraph{Completing the proof of the lemma.}
Starting from $Q_0=1$, iterating this recurrence gives
\[
Q_k\le 3^k+O(q^2\sqrt B)\sum_{t=0}^{k-1}3^t
=O(3^kq^2\sqrt B).
\]
Since $q=\lfloor B^{1/8}\rfloor$ and $k=O((\log B)^{1/3})$, we have $q^2\sqrt B\le B^{3/4}$ and $3^k=B^{o(1)}$. Thus $Q_k\le B^{3/4+o(1)}$. Recall that any independent set of density $\rho$ satisfies $Q_k\ge B\rho^2/3^k$. Consequently,
\[
\rho^2\le \frac{3^kQ_k}{B}\le B^{-1/4+o(1)},
\qquad \rho\le B^{-1/8+o(1)}\le B^{-1/16}
\]
for sufficiently large $B$. For each fixed input labeling, the final histories are equiprobable and correspond bijectively to outcomes (the empty position and ordinary messages recover the history). A set containing no adjacent pair is an independent set, so its probability equals its density and is at most $B^{-1/16}$. The offsets were chosen simultaneously for every input labeling. This establishes exchange; comparison and the alphabet bound were established above. Hence both required properties hold.\hfill$\square$

\section{\texorpdfstring{Tight}{Tight} deterministic approximation under SOS and \texorpdfstring{$c$}{c}-SC}
\label{sec:deterministic}

The preceding section shows that $c$-single crossing alone cannot yield a universally truthful approximation factor depending solely on $c$ for any fixed $c>1$. We next show that adding SOS allows us to achieve a $c$-approximation, even with a deterministic truthful mechanism.

For each bidder define the own-minimum baseline and allocation weight
\begin{equation}\label{det:weight-definition}
 b_i(\mathbf{s})=v_i(0_i,\mathbf{s}_{-i}),\qquad
 w_i(\mathbf{s})=c\,v_i(\mathbf{s})-(c-1)b_i(\mathbf{s}).
\end{equation}
The weights determine allocation only; utilities and payments use the
original valuation functions.

{
\begin{theorem}\label{det:main}
For monotone SOS valuations satisfying $c$-SC, allocating the
item to a bidder of maximum weight $w_i(\mathbf{s})$, with arbitrary and consistent tie-breaking, and critical-value payments, gives a deterministic
ex-post IC and IR $c$-approximation.
\end{theorem}
\begin{proof}
Suppose bidder $i$ wins at $\mathbf{s}$ and increases her signal,
producing $\mathbf{s}'$. Her baseline $b_i$ is independent of $s_i$, so
\[
 w_i(\mathbf{s}')-w_i(\mathbf{s})
 =c\bigl(v_i(\mathbf{s}')-v_i(\mathbf{s})\bigr).
\]
For each rival $j$, SOS for $v_j$ implies
\[
 b_j(\mathbf{s}')-b_j(\mathbf{s})
 \ge v_j(\mathbf{s}')-v_j(\mathbf{s}).
\]
Indeed, the marginal contribution of the increase in $s_i$ is weakly
larger when $s_j$ is at its minimum. The changes in the two allocation weights therefore satisfy
\begin{align*}
 w_j(\mathbf{s}')-w_j(\mathbf{s})
 &=c\bigl(v_j(\mathbf{s}')-v_j(\mathbf{s})\bigr)
   -(c-1)\bigl(b_j(\mathbf{s}')-b_j(\mathbf{s})\bigr)\\
 &\le v_j(\mathbf{s}')-v_j(\mathbf{s})\\
 &\le c\bigl(v_i(\mathbf{s}')-v_i(\mathbf{s})\bigr)
 =w_i(\mathbf{s}')-w_i(\mathbf{s}).
\end{align*}
The first equality expands $w_j$. The first inequality follows by SOS, and the second
inequality is $c$-single crossing for the increase in bidder $i$'s
signal.
Thus every difference $w_i-w_j$ weakly increases. Bidder $i$ remains
a maximizer, and every bidder tied with her at $\mathbf{s}'$ was also
tied with her at $\mathbf{s}$. Consistent tie-breaking therefore continues to select $i$. Lemma~\ref{lem:implementation} now gives
ex-post IC and IR with critical-value payments.

For welfare, monotonicity and nonnegativity give
$0\le b_i(\mathbf{s})\le v_i(\mathbf{s})$ for every $i$. Thus
$v_i(\mathbf{s})\le w_i(\mathbf{s})\le c\,v_i(\mathbf{s})$.
If $i^*$ is a highest-valued bidder and $a$ is the winner, then
\[
 c\,v_a(\mathbf{s})\ge w_a(\mathbf{s})
 \ge w_{i^*}(\mathbf{s})\ge v_{i^*}(\mathbf{s}).
\]
\end{proof}
}

The weights need not be nondecreasing in other bidders' signals. The
proof uses relative monotonicity, rather than treating $w$ as another
coordinatewise monotone valuation system. Computing them requires at
most $2n$ value queries. A winner pays her original value at her least
winning signal; binary search on her finite signal domain finds that
signal using $O(1+\log|S_i|)$ allocation evaluations.

{The factor $c$ is tight. For every $c>1$, the
deterministic lower bound of Eden et al.~\cite{EFFG18} already holds
for two bidders with binary signals and additive valuations, which
are SOS. Appendix~\ref{app:det-single-lower} gives their proof for
completeness. At $c=1$, the mechanism allocates efficiently.}
Appendix~\ref{app:matroids} extends the $c$-approximation to matroids. For general downward-closed feasibility, Appendix~\ref{app:impossibility} shows that when the largest feasible set has size $r<n$, the tight
worst-case approximation factor for deterministic truthful mechanisms is $cr$.

\section{When each bidder depends on at most one rival}\label{sec:one-rival}

In this section we consider settings in which each bidder's value may depend on her
own signal and on the signal of at most one rival. We assume only that
valuations are monotone and impose neither SOS nor single crossing.
Although each bidder's value depends on at most one rival's signal,
her own signal may affect the values of any number of rivals.

The permitted dependencies are public. Draw an arc $i\to j$ if bidder
$i$'s value may depend on bidder $j$'s signal, and let $G$ be the
undirected graph obtained by ignoring the orientations. 

We show that the tight approximation factor for universally truthful mechanisms has
a combinatorial characterization: it equals the fractional chromatic
number of the bidders' dependency graph $\chi_f(G)$.

To see how this graph enters the mechanism, consider an independent
set $I$ of $G$. No bidder in $I$ depends on the signal of another
bidder in $I$. Thus, once the reports outside $I$ are fixed, raising
a bidder's signal can increase her own value while leaving every
other bidder's value in $I$ unchanged. The mechanism can therefore
allocate truthfully to a highest-valued bidder in $I$.

Let $\mathcal I(G)$ denote the family of independent sets of $G$. A fractional coloring assigns nonnegative weights $w_I$ to sets $I\in\mathcal I(G)$ such that $\sum_{I:\,i\in I}w_I\ge1$ for every vertex $i$. The fractional chromatic number $\chi_f(G)$ is the minimum total weight $\sum_{I\in\mathcal I(G)}w_I$ of such a coloring.
The fractional chromatic number determines how well a random
independent set can cover the bidders. Its reciprocal, $1/\chi_f(G)$,
is the largest $p$ for which there is a distribution over independent
sets $I$ such that $\Pr[i\in I]\ge p$ for every bidder $i$.

\begin{theorem}\label{rival:main}
On a fixed one-rival dependency graph $G$, the tight approximation
factor for universally truthful mechanisms is $\chi_f(G)$. More explicitly,
\[
 \chi_f(G)=
 \begin{cases}
  1, & \text{if $G$ has no edges},\\
  2, & \text{if $G$ is bipartite and has an edge},\\
  (2r+1)/r, & \text{if the shortest odd cycle in $G$ has length $2r+1$}.
 \end{cases}
\]
The upper bound requires only monotonicity, and the mechanism is
individually rational. The matching lower bound holds even for additive
SOS valuations.
\end{theorem}

\begin{remark}
Under truthfulness in expectation the tight factor is $2$ on every one-rival graph with an edge, even under SOS (Appendix~\ref{app:rival-tie}). The two incentive requirements therefore give the same factor on bipartite graphs and different factors on every nonbipartite one-rival graph. On a triangle, truthfulness in expectation gives factor $2$, while universal truthfulness requires factor $3$.
\end{remark}

The triangle has tight worst-case factor $3$, the largest over one-rival graphs with $n\ge3$ bidders (add isolated bidders when $n>3$). 
Thus the factor-$3$ lower bound of Theorem~\ref{sosu:lower} already
holds for three bidders with additive SOS valuations, each of whom
depends on the signal of only one rival.
On a five-cycle the exact factor is $5/2$, and
on every bipartite graph with an edge it is $2$.
The theorem allows arbitrary interactions between the two signals
entering a bidder's value. Appendix~\ref{rival:finite-c} gives the exact
factor when these valuations also satisfy SOS and $c$-single crossing.

We prove the upper and lower bounds of Theorem~\ref{rival:main} in the following two subsections, respectively.

\subsection{Upper bound: The independent-set mechanism}\label{rival:mechanism}

Our upper bound is achieved by a universally truthful mechanism that randomly selects an independent set of the dependency graph and allocates the item to the bidder with the highest value within that set.
\begin{algorithm}[H]
\caption{The independent-set mechanism}

\begin{enumerate}
\item Compute an optimal fractional coloring of the dependency graph $G$, independently of the bidders' reports, and let $w_I$ denote the weight assigned to each independent set $I$.
\item Sample an independent set $I$ with probability $w_I/\chi_f(G)$.
\item If $I=\varnothing$, do not allocate the item. Otherwise, allocate the item to $i^*\in\arg\max_{i\in I}v_i(\mathbf s)$, breaking ties according to a fixed ordering and evaluating values at the full reported profile $\mathbf s$.
\end{enumerate}
\end{algorithm}
For any fixed $I$, a winner who raises her signal weakly increases her
own value and leaves every competitor's value unchanged. She therefore
keeps the item. Monotonicity for every fixed independent set gives universal truthfulness and individual
rationality by Lemma~\ref{lem:implementation}. At each profile, whenever
$I$ contains a fixed optimal bidder the mechanism obtains the full
optimum. Thus inclusion probability at least $p$ for every bidder gives
a $1/p$-approximation. By the fractional coloring constraints, the sampling distribution in the algorithm includes each bidder with probability $\sum_{I:\,i\in I}w_I/\chi_f(G)\ge1/\chi_f(G)$, yielding the claimed approximation.

Consider, for example, the cycle on bidders $1,2,3,4,5$ in that order.
An optimal fractional coloring assigns weight $1/2$ to each of the following five independent sets and zero to all others. Each vertex is covered with weight one, and no independent set has more than two vertices, so the total weight $5/2$ is optimal. Normalizing these weights gives the uniform distribution over
\[
 \{1,3\},\quad \{2,4\},\quad \{3,5\},\quad \{4,1\},\quad \{5,2\}.
\]
Each bidder appears twice. The expected welfare is at least two fifths
of the optimum, although a proper coloring of this graph needs three colors.

To obtain the explicit formula in Theorem~\ref{rival:main}, observe
that a connected component has at most as many edges as vertices,
since each edge arises from an outgoing arc and each vertex has at
most one. A component therefore has at most one cycle. On a bipartite
component, choosing one side with equal probabilities includes each
bidder with probability $1/2$. The two endpoints of an edge cannot
both be included, so $1/2$ is best possible when there is an edge.
On a cycle of length $2t+1$, an independent set contains at most $t$
vertices. A random rotation of a set of $t$ alternating vertices
attains inclusion probability $t/(2t+1)$ at every vertex.

Let $p$ be the reciprocal of the factor displayed in the theorem.
On each cycle, or on an entire bipartite component, first use the
distribution just described and then, if necessary, retain each
selected bidder with the probability that gives marginal $p$. On a
tree attached to an odd cycle, work outward from the cycle. Given a
parent of marginal $p$, include its child with probability $p/(1-p)$
if the parent is absent, and exclude the child otherwise. This gives
the child marginal $p$ and keeps the set independent. Here $p\le1/2$
whenever $G$ has an edge. For an edgeless graph simply include
everyone. The edge bound and the bound on the shortest odd cycle show
that the resulting common marginal is the greatest possible.

\subsection{Matching lower bound}
\label{rival:cycle-lower}

For each $\alpha<\chi_f(G)$ we exhibit a finite instance respecting $G$ on which every universally truthful mechanism fails to guarantee an $\alpha$-approximation. We first treat an odd cycle, using the construction of Theorem~\ref{sosu:lower} when the cycle is a triangle. The signal alphabet may grow as $\alpha$ approaches $\chi_f(G)$.

Let $g=2r+1$ be the length of a shortest odd cycle. Its edges must be
oriented consistently, since its $g$ edges use all $g$ outgoing arcs of
its vertices. Index the cycle modulo $g$ so that $i\to i+1$. Give the
cycle bidders linear valuations
\[
                       v_i(\mathbf{s})=s_{i+1}+s_i/B
\]
for $B>2$. All other bidders may have value zero and a single signal.
Fix an integer $m\ge g$ and give each cycle bidder the signal levels
$0$ and $h(u)=B^{m-u}$ for $1\le u\le m$.

For $a\in\mathbb{Z}/g\mathbb{Z}$ and $u_1<\cdots<u_{g-1}$, give bidder
$a+j-1$ the signal $h(u_j)$, for $j=1,\ldots,g-1$, and give bidder
$a-1$ signal zero. On this profile bidder $a-1$ is the unique optimum,
of value $M=h(u_1)$. Every rival is worth at most $2M/B$. Call a
deterministic allocation \emph{successful} on this profile if it serves
$a-1$.

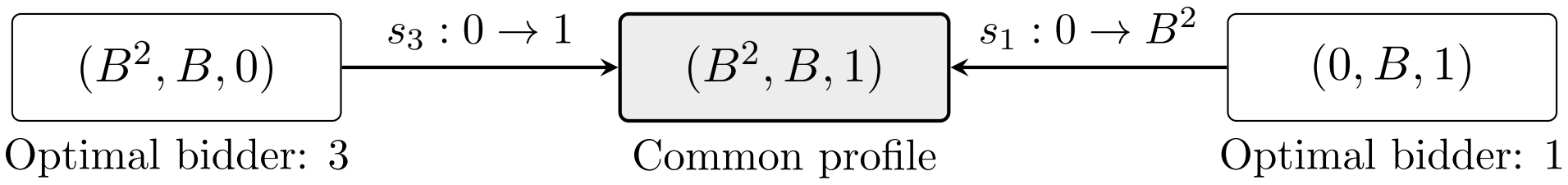
\begin{figure}[htbp]
\centering
\normalcolor
\begin{tikzpicture}[
  x=1cm,y=1cm,>=stealth,
  profile/.style={draw,rounded corners=2pt,minimum height=0.86cm,
                  minimum width=2.65cm,inner sep=3pt},
  note/.style={font=\small,align=center}
]
\node[profile] (left) at (-4.9,0) {$(B^2,B,0)$};
\node[profile,thick,fill=black!7] (both) at (0,0) {$(B^2,B,1)$};
\node[profile] (right) at (4.9,0) {$(0,B,1)$};
\draw[->,thick] (left.east) -- node[above,note] {$s_3:0\to 1$} (both.west);
\draw[->,thick] (right.west) -- node[above,note] {$s_1:0\to B^2$} (both.east);
\node[note,anchor=north] at (left.south) {Optimal bidder: $3$};
\node[note,anchor=north] at (both.south) {Common profile};
\node[note,anchor=north] at (right.south) {Optimal bidder: $1$};
\end{tikzpicture}
\caption{Two starting profiles on the triangle, with $v_i(\mathbf{s})=s_{i+1}+s_i/B$
and $B>2$. Each arrow raises only the optimal bidder's signal. If a
deterministic truthful rule selects her at the start of an arrow, it must
also select her at the common profile. Thus each deterministic rule in a
universally truthful lottery can succeed on at most one of the two starting profiles.}
\label{fig:one-rival-common-profile}
\end{figure}

Consider $u_1<\cdots<u_g$ and form two profiles. In the first, the
positive signals are $h(u_1),\ldots,h(u_{g-1})$, starting at bidder $a$.
In the second, they are $h(u_2),\ldots,h(u_g)$, starting at bidder $a+1$.
Raise $s_{a-1}$ from zero to $h(u_g)$ in the first profile, or raise
$s_a$ from zero to $h(u_1)$ in the second. In each case only the
optimal bidder raises her signal. Both changes lead to the same full profile. Since own values
strictly increase, Lemma~\ref{lem:necessary-monotonicity} implies that a
deterministic truthful rule that serves a candidate before the change
must still serve her afterward. The two optimal bidders are different, so the
rule cannot succeed at both starting profiles.
Figure~\ref{fig:one-rival-common-profile} illustrates the conflict on a
triangle. Selecting bidder~$3$ at the left profile forces her to win
at the middle profile. Selecting bidder~$1$ at the right profile
forces bidder~$1$ to win at that same middle profile.

The following lemma translates these pairwise conflicts into a bound
on the probability of success. The randomness in its application is
one draw of a deterministic rule for \emph{all} profiles.

\begin{lemma}\label{rival:windows}
Fix $g\ge3$ and $d=g-1$. For each increasing $d$-tuple $I$ from $[m]$,
let $X_I$ be a random vector of $g$ bits, indexed by
$a\in\mathbb{Z}/g\mathbb{Z}$. Suppose that, almost surely, for every
$u_1<\cdots<u_g$ and every $a$,
\[
 X^a_{(u_1,\ldots,u_{g-1})}
 X^{a+1}_{(u_2,\ldots,u_g)}=0.
\]
If for arbitrarily large $m$ there are such arrays with
$\Pr[X_I^a=1]\ge p$ for every $I,a$, then $gp\le\lfloor g/2\rfloor$.
\end{lemma}

\begin{proof}
First we obtain an infinite array whose law is invariant under
increasing relabelings of the indices. Extend the finite arrays by
zeros outside $[m]$. A diagonal subsequence of their finite-dimensional
laws gives an array on the increasing $d$-tuples of positive integers.
The marginal bounds and the zero products pass to the limit.

For each $t\ge d$, the joint law induced on the $d$-subsets of a
$t$-element set, taken in increasing order, belongs to a fixed
finite-dimensional probability simplex. For each $k\ge d$, partition
each of the simplices for $d\le t\le k$ into finitely many cells of
diameter at most $1/k$ in total variation. Color each $t$-set by the cell
containing its law. Successive applications of the infinite Ramsey
theorem give nested infinite sets $H_k$ such that, for each $t\le k$
with $t\ge d$, all $t$-sets from $H_k$ have laws in the same cell.
Relabel each $H_k$ in increasing order by the positive integers and
take a further subsequential limit of the finite-dimensional laws.
For each $t$, the induced law on any increasing $t$-tuple is now the
same. The marginal bounds and zero products still hold.

Kallenberg's extension criterion~\cite[Corollary~7.16]{Kallenberg2005}
states that such an array, invariant in law under increasing
relabelings, extends in distribution to an array on ordered tuples of
distinct indices whose joint law is invariant under finite permutations.
The entries here take values in the finite space $\{0,1\}^g$. Write
$Y$ for the extension. Fix $g$ distinct indices
$\ell_0,\ldots,\ell_{g-1}$ and read their subscripts cyclically. Put
\[
 Z_a=Y^a_{(\ell_a,\ell_{a+1},\ldots,\ell_{a+g-2})}.
\]
A permutation can send $(\ell_a,\ldots,\ell_{a+g-1})$ to $(1,\ldots,g)$
in that order. It follows that $Z_aZ_{a+1}=0$ almost surely and
$\Pr[Z_a=1]\ge p$. Thus the labels $a$ for which $Z_a=1$ form an
independent set of the $g$-cycle. Taking expectations gives
$gp\le\mathbb{E}[\sum_a Z_a]\le\lfloor g/2\rfloor$.
\end{proof}

To finish the odd-cycle lower bound, suppose a universally truthful
mechanism could guarantee some $\alpha<g/r$ on all the instances above.
Choose $B$ large enough that
\[
                   \frac{1/\alpha-2/B}{1-2/B}>\frac{r}{g}.
\]
The left-hand side is a lower bound on the probability of success at
every profile in the construction, since failure earns at most $2M/B$.
For each $m$, draw one deterministic rule from the mechanism and record
the profiles at which it succeeds. The conflicts between consecutive
windows of $g-1$ indices give exactly the zero products in
Lemma~\ref{rival:windows}, contradicting its conclusion for arbitrarily
large $m$. The valuations in this construction are SOS.

It remains to consider bipartite graphs. If $G$ has an edge,
the two-bidder example of Proposition~\ref{param:lower} embeds on any
permitted arc: only one bidder's signal enters a rival's value. The
example gives a lower bound of $2-1/c$ for every $c>1$. Since
Theorem~\ref{rival:main} places no bound on $c$, taking $c$ arbitrarily
large gives the required lower bound of $2$. If $G$ has no edges,
the independent-set mechanism with $I=[n]$ is efficient.

% Open questions retained in the source for a later version.
% \section{Open questions}\label{sec:open}
% \begingroup
% Under SOS alone the optimal universally truthful approximation is $3$
% for every $n\ge3$ (Theorems~\ref{sosu:main} and~\ref{sosu:lower}).
% {For the one-rival class, Theorem~\ref{rival:main} gives the
% exact factor on every dependency graph, and a triangle already
% requires $3$. Under SOS and $c$-single crossing,
% Theorem~\ref{rival:finite-c-main} gives the exact dependence on $c$
% for that class. What is the optimal universally truthful factor as
% a function of $c$ when each bidder may depend on arbitrarily many
% rivals?}
%
% Under $c$-SC alone, what is the tight dependence on $n$ between
% Theorems~\ref{unres:lower} and~\ref{unres:log-main} for fixed $c>1$?
% \endgroup
%

\paragraph{AI disclosure.}
The results in this paper were obtained with the assistance of
ChatGPT Astra. 
The author takes responsibility
for the statements and proofs in the paper.

\begingroup
\renewcommand{\refname}{References}
\bibliographystyle{plainnat}
\bibliography{references}
\endgroup
\appendix

\section{A refinement of the logarithmic approximation}\label{app:improved-log}
In this appendix, we give the sharper approximation guarantee mentioned following Theorem~\ref{unres:log-main}.

\begin{corollary}\label{unres:pair}
For $n\ge2$ the factor improves to $2-1/c+c(H_n-H_2)$.
For $n=2$ this is tight even for truthfulness in expectation.
\end{corollary}
\begin{proof}
The preceding proof recovers the expected maximum of a pair using the singleton and pair terms of the telescoping sum. We can recover the same quantity with smaller total weight by using a stronger allocation rule for pairs. All rules and weights for $r\ge3$ remain unchanged.

For a pair $A_2=\{i,j\}$, fix a priority order with $i$ first. Use the rule of Eden et al.~\cite[Theorem~1]{EFFG18}: bidder $i$ wins if there exists a signal $t_i\le s_i$ at which $v_i(t_i,\mathbf{s}_{-i})>cv_j(t_i,\mathbf{s}_{-i})$; otherwise $j$ wins. The idea is to give $i$ priority once she has demonstrated sufficient dominance, even if that dominance weakens as her own signal increases.

To see monotonicity, raising $s_i$ preserves any existing witness $t_i$. Raising $s_j$ cannot create a witness for $i$, because at each fixed $t_i$, $c$-SC implies that $v_i-cv_j$ is nonincreasing in $s_j$. Hence a winning bidder remains a winner when raising her own report.

If $j$ wins, no witness exists, in particular not at $t_i=s_i$, so $v_i(\mathbf{s})\le cv_j(\mathbf{s})$. If $i$ wins, at the witness we have $v_j<cv_i$ (as $c\ge1$ and values are nonnegative). More importantly, $v_j\le cv_i$ at the witness, and this inequality persists as $i$ raises her signal to $s_i$ by $c$-SC. Thus in either case the winner $w$ and loser $\ell$ satisfy $v_\ell(\mathbf{s})\le cv_w(\mathbf{s})$.

Conditional on $A_2$, the first bidder is uniform in the pair, so $\mathbb E[W_1\mid A_2]=(v_w+v_\ell)/2$, where values are evaluated at $\mathbf{s}$. Also $W_2=v_w$. We can therefore recover the maximum $M_2$ using weights $2-2/c$ and $1/c$:
\[
(2-2/c)\mathbb E[W_1\mid A_2]+W_2/c
=v_w+(1-1/c)v_\ell\ge M_2.
\]
Indeed, if $w$ has the larger value, the inequality follows from nonnegativity. Otherwise $M_2=v_\ell$, and $v_w\ge v_\ell/c$ gives the inequality.

Choose the prefix length independently of the permutation with these new first two weights and weight $c/r$ for $r\ge3$, normalized by
\[
Z'=2-1/c+c(H_n-H_2).
\]
All weights are nonnegative, including when $c=1$. Taking expectations of the pair inequality and applying the welfare guarantees of Theorem~\ref{unres:log-main} to the remaining terms gives
\begin{align*}
Z'\mathbb E[W_R]&\ge\mathbb E[M_2]+\sum_{r=3}^n\frac1r\mathbb E[M_r-M'_r]\\
&=\mathbb E[M_2]+\sum_{r=3}^n(\mathbb E[M_r]-\mathbb E[M_{r-1}])\\
&=\operatorname{OPT}(\mathbf{s}).
\end{align*}
The lottery is universally truthful and IR by Lemma~\ref{lem:implementation}. The first two weights now sum to $2-1/c<1+c/2$, yielding the claimed improvement. For $n=2$ the matching lower bound is Proposition~\ref{param:lower}.
\end{proof}

{
\section{The deterministic single-item lower bound}
\label{app:det-single-lower}
For completeness, we recall the two-bidder construction establishing tightness of the deterministic factor.

\begin{proposition}[Eden et al.~\cite{EFFG18}]\label{det:lower}
For every $c>1$, no deterministic ex-post truthful mechanism can
guarantee an approximation factor strictly below $c$, even for two
bidders with binary signals and additive valuations satisfying $c$-SC.
\end{proposition}
\begin{proof}
Consider $v_1(s_1,s_2)=s_1+c s_2$ and $v_2(s_1,s_2)=c s_1+s_2$,
where $s_1,s_2\in\{0,1\}$. Both valuations are additive in the
signals, hence SOS, and they satisfy $c$-SC. At $(0,1)$ the two values
are $c$ and $1$, so an approximation factor strictly below $c$ forces
bidder~$1$ to win. Likewise, bidder~$2$ must win at $(1,0)$. Each
bidder's value increases strictly in her own signal, so ex-post
truthfulness requires her to keep the item when only her signal
increases (Lemma~\ref{lem:necessary-monotonicity}). Both bidders would therefore have to win at $(1,1)$,
contradicting feasibility.
\end{proof}
}

\section{Extension of the deterministic mechanism to matroid feasibility}
\label{app:matroids}

We extend the deterministic single-item theorem to single-parameter matroid environments. Each bidder $i$ has the same scalar signal and
value $v_i(\mathbf{s})$ as in the main model; her value is
$v_i(\mathbf{s})$ if served and zero otherwise. Feasibility is specified
by a fixed matroid $\mathcal M=([n],\mathcal I)$ on the bidders.
Thus $\mathcal I$ contains the empty set, is closed under taking
subsets, and satisfies the augmentation property: if $A,B\in\mathcal I$
and $|A|<|B|$, some $j\in B\setminus A$ satisfies
$A\cup\{j\}\in\mathcal I$. The feasible sets and their matroid are
public and independent of the reports. Serving $A\in\mathcal I$
produces welfare $\sum_{i\in A}v_i(\mathbf{s})$.

\paragraph{Allocation rule.}
Compute
\[
 w_i(\mathbf{s})
 =c\,v_i(\mathbf{s})-(c-1)v_i(0_i,\mathbf{s}_{-i}).
\]
Sort bidders by decreasing $w_i(\mathbf{s})$, breaking ties consistently by an
arbitrary bidder order chosen before the reports are received. Starting with the empty set, scan the list and accept a
bidder exactly when adding her preserves membership in $\mathcal I$.
Denote the resulting set by $A(\mathbf{s})$.

\begin{lemma}[Greedy acceptance and predecessor sets]
\label{app:greedy-prefix}
Let $P_i$ be the set of bidders preceding $i$ in a fixed ordering, and
write $r$ for the matroid rank function. Matroid greedy accepts $i$ if
and only if
\[
 r(P_i\cup\{i\})>r(P_i).
\]
In particular, if $i$ is accepted and her predecessor set subsequently
shrinks, she remains accepted, regardless of how the other bidders
are reordered.
\end{lemma}
\begin{proof}
The bidders accepted before $i$ form a maximal independent subset of
$P_i$, and hence a basis of the restriction of the matroid to $P_i$.
Such a basis has the same matroid closure as $P_i$. Consequently,
adding $i$ preserves independence exactly when $i$ lies outside that
closure, equivalently when adjoining $i$ increases the rank.
If $P_i'\subseteq P_i$, then
$\operatorname{cl}(P_i')\subseteq\operatorname{cl}(P_i)$.
An element outside the latter closure is therefore also outside the
former.
\end{proof}

\begin{theorem}[Deterministic approximation under matroid feasibility]
\label{app:matroid-theorem}
For nonnegative, coordinatewise nondecreasing SOS valuations satisfying
$c$-SC, the allocation rule above is deterministic and monotone in
each bidder's own signal. It admits ex-post incentive-compatible and
individually rational payments and satisfies
\[
 \sum_{i\in A(\mathbf{s})}v_i(\mathbf{s})
 \ge \frac1c
       \max_{O\in\mathcal I}\sum_{i\in O}v_i(\mathbf{s})
 \qquad\text{for every }\mathbf{s}.
\]
{The factor $c$ is tight in the worst case, even for a rank-one matroid.}
\end{theorem}
\begin{proof}
Suppose $i\in A(\mathbf{s})$, and let $\mathbf{s}'$ increase only
bidder $i$'s signal. {As shown in the proof of Theorem~\ref{det:main}, every difference $w_i-w_j$ weakly increases.} A bidder that did not precede $i$ at
$\mathbf{s}$ therefore cannot precede her at $\mathbf{s}'$:
a strict inequality cannot reverse, and any equality is resolved by
the same tie-breaking rule. Hence the new predecessor set of $i$ is a
subset of the old one. Lemma~\ref{app:greedy-prefix} proves that $i$
remains accepted. Monotone implementation
(Lemma~\ref{lem:implementation}) gives the incentive and
individual-rationality guarantees.

{The weight bounds proved in Theorem~\ref{det:main} give $v_i(\mathbf{s})\le w_i(\mathbf{s})\le c v_i(\mathbf{s})$.}
All transformed weights are nonnegative, so the matroid greedy
theorem implies that $A(\mathbf{s})$ maximizes their sum over
$\mathcal I$. If $O$ is an original-welfare maximizer, then
\[
 \begin{split}
 c\sum_{i\in A(\mathbf{s})}v_i(\mathbf{s})
 &\ge \sum_{i\in A(\mathbf{s})}w_i(\mathbf{s})\\
 &\ge \sum_{i\in O}w_i(\mathbf{s})
 \ge \sum_{i\in O}v_i(\mathbf{s}).
 \end{split}
\]
This proves the approximation.

{For tightness, the instance in Proposition~\ref{det:lower}
is a single-item auction and hence a rank-one matroid environment.}
\end{proof}

\paragraph{Payments and computation.}
For fixed $\mathbf{s}_{-i}$, let $\tau_i$ be bidder $i$'s minimum
winning signal whenever a winning signal exists. Charge a served
bidder $v_i(\tau_i,\mathbf{s}_{-i})$ and charge an unserved bidder zero.
These payments use the original values, not the transformed weights.
Computing the weights takes at most $2n$ value queries. Given a
matroid independence oracle, greedy uses $O(n\log n)$ comparisons
and at most $n$ independence queries. A winning bidder's threshold
on a finite signal domain can be found by binary search.

{The matroid assumption restricts the feasible sets, and SOS restricts the valuation functions.} It is essential to this proof through
Lemma~\ref{app:greedy-prefix}. {The next appendix shows that for general downward-closed feasibility,
the worst-case factor grows with the maximum size of a feasible set.}

\section{Downward-closed single-parameter environments}
\label{app:impossibility}
\label{app:downward}

A family $\mathcal I\subseteq 2^{[n]}$ is downward closed if
$A\in\mathcal I$ and $B\subseteq A$ imply $B\in\mathcal I$.
The mechanism may serve any $A\in\mathcal I$, with welfare
$\sum_{i\in A}v_i(\mathbf{s})$. A bidder whose singleton is infeasible
can never be served and will be called a loop.

Theorem~B.1 in the full version of Eden et al.~\cite{EFFGK19} gives a deterministic lower bound of $n-1$ under ordinary single crossing. Their example depends on a single signal and therefore satisfies SOS. Scaling the external effects
in that construction and using our single-item theorem yields the
following parameterized consequence.

\begin{theorem}[Tight bound for downward-closed feasibility]
\label{app:downward-theorem}
{For every $n\ge2$ and $c\ge1$, there is a deterministic ex-post truthful
$c(n-1)$-approximation for $n$-bidder downward-closed environments
with SOS and $c$-SC valuations. This factor is tight.}
More generally, for $r\ge1$, a $cr$-approximation exists when every feasible set
has size at most $r$. {When $n\ge r+1$, the factor $cr$ is tight in the worst case even
among downward-closed families whose largest feasible set has exactly
$r$ bidders.}
\end{theorem}
\begin{proof}
For the upper bound, remove loops from the candidate set, while
retaining their reported signals in every valuation evaluation.
If all remaining bidders can be served together, doing so is
optimal and truthful. Otherwise, the largest feasible set has size
$r\le n-1$. Apply the deterministic single-item rule of
Theorem~\ref{det:main} to the nonloop bidders and serve its winner
alone. This is feasible, since every candidate's singleton is
feasible. Restricting the set of bidders being compared preserves
the proof of own-signal monotonicity and the factor-$c$ guarantee
relative to the highest-valued nonloop bidder. Therefore
\[
 \sum_{i\in A(\mathbf{s})}v_i(\mathbf{s})
 \ge \frac1c\max_{i:\{i\}\in\mathcal I}v_i(\mathbf{s})
 \ge \frac1{cr}\max_{O\in\mathcal I}
                        \sum_{i\in O}v_i(\mathbf{s}).
\]
Critical-signal payments implement the allocation. This also gives
the claimed $cr$ bound whenever the maximum feasible cardinality is
$r$, including the case in which serving all nonloops is feasible.

For the lower bound, take
\[
 \mathcal I=\{\{1\}\}\cup 2^{\{2,\ldots,n\}}.
\]
Only bidder $1$ has a varying signal $t\in\{0,1\}$; the other signal
domains may be singletons. For $H>0$, let
\[
 v_1(t)=1+Ht,\qquad v_j(t)=cHt
 \quad(2\le j\le n).
\]
All values are nonnegative and nondecreasing. They are additive in
signals and hence SOS, and increasing $t$ changes bidder $1$'s value
by $H$ and every rival's value by $cH$, so $c$-SC holds.

At $t=0$, every finite welfare approximation must serve bidder $1$.
Her own value increases strictly with $t$, so ex-post incentive
compatibility forces her to be served also at $t=1$. The only
feasible set containing her is $\{1\}$, and the mechanism's welfare
therefore equals $1+H$. Serving all other bidders gives welfare
$cH(n-1)$. Consequently the worst-case approximation ratio is at
least
\[
 \frac{cH(n-1)}{1+H}\longrightarrow c(n-1)
 \quad\text{as }H\longrightarrow\infty.
\]
For the degenerate boundary $c(n-1)=1$, factor one is already the
universal lower bound on any approximation ratio. If strict
own-signal increase is desired for every bidder, give each rival
an additional binary signal and add $\varepsilon s_j$ to $v_j$;
the two profiles used above keep all these signals at zero, and
the same argument applies.

For a maximum feasible cardinality $r$, use bidder $1$ and $r$
rivals in the same construction, adding loops if more bidders are
required. The largest feasible set has size $r$, and the lower
bound tends to $cr$.
\end{proof}

Thus, if the largest feasible set has $r$ bidders and $n\ge r+1$, the tight worst-case factor increases from $c$ for matroids to $cr$ for general downward-closed feasibility. The lower bound uses the feasibility constraint and monotonicity argument of Eden et al.~\cite{EFFGK19}.

\section{A parameterized randomized guarantee under SOS and \texorpdfstring{$c$}{c}-SC}
\label{sec:sos-parameter}

{ In Section~\ref{sec:unrestricted} we saw that under
$c$-SC alone the worst-case approximation factor grows with $n$
for every fixed $c>1$. Under the additional SOS assumption, the deterministic
mechanism of Theorem~\ref{det:main} then attains factor $c$.
In this appendix we show that randomization improves on this factor for every
$c>1$ while retaining universal truthfulness.} There is no restriction on the number of bidders or the sizes
of the finite signal spaces. The allocation combines full values with
the sampled proxy values used in the random-sampling approach
of~\cite{EFFGK19}. The analysis couples two outcomes of a single
bidder's sampling decision.

\begin{theorem}\label{thm:sos-parameter}
For every $c\ge1$, monotone SOS valuations satisfying $c$-SC
admit a prior-free, universally ex-post IC and IR mechanism with
approximation factor {$4c^2/(c+1)^2$.}
{For $c>1$ this factor is strictly smaller than $c$. At
$c=1$ the mechanism is efficient.}
\end{theorem}

\subsection{The allocation rule}
\label{subsec:sos-parameter-rule}

Break ties consistently according to an arbitrary bidder order chosen before reports are received. Independently place every bidder in a sample
$A\subseteq[n]$ with probability $p\in[0,1)$, and write
$B=[n]\setminus A$ for the eligible bidders. For $i\in B$, define
\[
 P_i^A(\mathbf{s})
 =v_i(s_i,\mathbf{s}_A,\mathbf{0}_{B\setminus\{i\}}),
 \qquad
 T_i^A(\mathbf{s})
 =v_i(\mathbf{s})+(c-1)P_i^A(\mathbf{s}).
\]
The notation in the proxy retains the reports of $i$ and all bidders
in $A$, and sets every other coordinate to its minimum.
Allocate to a maximum-score bidder in $B$, using the same tie-breaking rule. If $B$ is empty, withhold the item. Denote this mechanism
by $S_p$. {Write $x^{S_p}$ for its allocation rule, so
$x_i^{S_p}(\mathbf{s})$ is the probability, over the draw of $A$, that
bidder $i$ wins at $\mathbf{s}$.}

Before analyzing welfare, we verify monotonicity for every fixed sample.

\begin{lemma}\label{lem:sos-parameter-monotonicity}
For each fixed sample $A$, the allocation of $S_p$ is monotone in
every bidder's own signal. Consequently $S_p$ is universally
ex-post IC and IR with original-value critical payments.
\end{lemma}
\begin{proof}
A sampled bidder is never served. Fix an eligible bidder $i$ and
profiles $\mathbf{s},\mathbf{s}'$ differing only by an increase
from $s_i$ to $s_i'$. SOS gives
\[
 P_i^A(\mathbf{s}')-P_i^A(\mathbf{s})
 \ge v_i(\mathbf{s}')-v_i(\mathbf{s}),
\]
because the other coordinates used in the proxy are no larger than
their actual reports. Hence
\[
 T_i^A(\mathbf{s}')-T_i^A(\mathbf{s})
 \ge c\bigl(v_i(\mathbf{s}')-v_i(\mathbf{s})\bigr).
\]
For an eligible rival $j$, the proxy $P_j^A$ fixes coordinate $i$
at its minimum, so it is unchanged. By $c$-SC,
\[
 T_j^A(\mathbf{s}')-T_j^A(\mathbf{s})
 =v_j(\mathbf{s}')-v_j(\mathbf{s})
 \le c\bigl(v_i(\mathbf{s}')-v_i(\mathbf{s})\bigr).
\]
Thus every difference $T_i^A-T_j^A$ is nondecreasing when $i$
raises her report. If $i$ wins before the increase, consistent tie-breaking
therefore keeps her as the winner afterward.

For the deterministic rule associated with $A$, charge a winner
$i$ the original value $v_i(\tau_i,\mathbf{s}_{-i})$, where $\tau_i$
is her least winning signal, and charge a loser zero. These payments
implement ex-post IC and IR on the finite ordered domains.
The sample is drawn independently of reports, proving the universal
guarantee.
\end{proof}

\subsection{A coupling of the optimal bidder's two sampling outcomes}

{We first record the consequence of SOS used to bound a
bidder's expected proxy.}
\begingroup
\begin{lemma}[Random subset preservation]\label{sosrand:subset-preservation}
Fix a profile, disjoint coordinate sets $F,N$, and a nonnegative
SOS valuation $v$. Independently retain each coordinate in $N$ with
probability $p$, obtaining $R\subseteq N$. Then
\[
 \mathbb E_R[v(\mathbf{s}_F,\mathbf{s}_R,\mathbf{0}_{-(F\cup R)})]
 \ge p\,v(\mathbf{s}_{F\cup N},\mathbf{0}_{-(F\cup N)})
      +(1-p)v(\mathbf{s}_F,\mathbf{0}_{-F}).
\]
\end{lemma}
\begin{proof}
Restrict $v$ to the reported-or-minimum choices for coordinates in
$N$, keeping coordinates in $F$ fixed and all other coordinates at
their minima. This gives a monotone submodular set function $f$.
Order the coordinates of $N$. In the telescoping expansion of
$f(R)-f(\varnothing)$, the contribution of a retained coordinate is
at least its contribution when every preceding coordinate is
retained. Taking expectations proves
$\mathbb E[f(R)]-f(\varnothing)\ge p(f(N)-f(\varnothing))$.
\end{proof}
\endgroup

With the subset preservation bound in hand, we can characterize the welfare guarantee of the sampling family for each sampling probability.

\begin{theorem}\label{thm:sos-parameter-sampling}
Let $\beta=1/c$ and $q=1-p$. At every profile $\mathbf{s}$,
\[
 W(x^{S_p},\mathbf{s})
 \ge q\min\{1,p+\beta\}\operatorname{OPT}(\mathbf{s}).
\]
For each fixed $p$, this welfare fraction is best possible for the
specified family $S_p$.
\end{theorem}
{The welfare argument uses SOS and monotonicity. The $c$-single-crossing
assumption enters the incentive argument in
Lemma~\ref{lem:sos-parameter-monotonicity}.}
\begin{proof}
{Fix $\mathbf{s}$ with $\operatorname{OPT}(\mathbf{s})>0$, and
let $i^\star$ be a highest-valued bidder. Sample all bidders other
than $i^\star$, and condition on the resulting set $A$. There are two
outcomes left. With probability $q$, bidder $i^\star$ is eligible and
the sample is $A$. With probability $p$, she is sampled and the sample
is $A\cup\{i^\star\}$. Write $W_0$ and $W_1$ for the welfare in
these two outcomes, respectively, and let
\[
 x=\frac{P_{i^\star}^A(\mathbf{s})}{\operatorname{OPT}(\mathbf{s})}\in[0,1].
\]

If $i^\star$ wins in the first outcome, then
$qW_0+pW_1\ge q\operatorname{OPT}(\mathbf{s})$. Otherwise, some
eligible rival $j$ wins with score at least
\[
 T_{i^\star}^A(\mathbf{s})
   =\operatorname{OPT}(\mathbf{s})\bigl(1+(c-1)x\bigr).
\]
Bidder $j$ remains eligible in the second outcome. Her proxy weakly
increases because it now includes the signal of $i^\star$. Thus the
winning score in each outcome is at least $T_{i^\star}^A(\mathbf{s})$.
For any sample, a bidder's proxy is at most her true value, so her
score is at most $c$ times her value. It follows that, in this case,
\[
 W_0,W_1\ge\frac{T_{i^\star}^A(\mathbf{s})}{c}
 =\operatorname{OPT}(\mathbf{s})\bigl(\beta+(1-\beta)x\bigr).
\]
Combining the two cases gives
\[
 \frac{qW_0+pW_1}{\operatorname{OPT}(\mathbf{s})}
 \ge f(x):=\min\{q,\beta+(1-\beta)x\}.
\]

If $q\le\beta$, then $f(x)=q$ for every $x\in[0,1]$, as desired.
Suppose $q\ge\beta$. Since $f$ is concave, it lies above the line
joining $f(0)=\beta$ and $f(1)=q$. Hence $f(x)\ge\beta+(q-\beta)x$.
In the proxy of $i^\star$, her own signal is always retained and each
other signal is retained independently with probability $p$.
Lemma~\ref{sosrand:subset-preservation} therefore gives
\[
 \mathbb E_A[P_{i^\star}^A(\mathbf{s})]
 \ge p\,\operatorname{OPT}(\mathbf{s})
      +(1-p)v_{i^\star}(s_{i^\star},\mathbf{0}_{-i^\star})
 \ge p\,\operatorname{OPT}(\mathbf{s}).
\]
Thus $\mathbb E_A[x]\ge p$. Taking expectations over $A$ gives
\[
 \frac{W(x^{S_p},\mathbf{s})}{\operatorname{OPT}(\mathbf{s})}
 \ge\beta+(q-\beta)p=q(\beta+p).
\]
This proves the welfare bound in both ranges. When
$\operatorname{OPT}(\mathbf{s})=0$, the bound holds trivially.}

To see that the bound is tight when $q\le\beta$, take a single positive bidder with
constant value one and zero-valued rivals. Welfare is exactly $q$.
For $q\ge\beta$ and $c>1$, take two bidders, with only bidder $1$
having an informative binary signal, and set
\[
 v_1(\mathbf{s})=\varepsilon+\beta s_1,\qquad
 v_2(\mathbf{s})=s_1,
 \qquad 0<\varepsilon<1-\beta.
\]
These valuations are additive in signals, hence SOS, and are
$c$-SC. At $s_1=1$, the optimum equals one. {Whenever
bidder~$1$ is eligible, her score is $c(\beta+\varepsilon)=1+c\varepsilon$.
If bidder~$2$ is also eligible, her proxy omits $s_1$, so her score
is one. Thus bidder~$1$ wins whenever she is eligible.}
If bidder $1$ is sampled and bidder $2$ is eligible, bidder $2$
wins. Hence the expected welfare is
\[
 q(\beta+\varepsilon)+pq
 \longrightarrow q(\beta+p)
 \quad\text{as }\varepsilon\downarrow0.
\]
For $c=1$, the same constant-value example attains the bound for every $p$.
\end{proof}

\begin{proof}[Proof of Theorem~\ref{thm:sos-parameter}]
On the range $q\ge\beta$, the guaranteed welfare fraction is
$(1-p)(\beta+p)$, maximized at
\[
 p^*=\frac{1-\beta}{2}=\frac{c-1}{2c},
 \qquad q^*=\frac{c+1}{2c}.
\]
The resulting welfare fraction is
$(1+\beta)^2/4=(c+1)^2/(4c^2)$.
On the other range the guarantee is $q\le\beta$, and
$\beta\le(1+\beta)^2/4$, so it cannot improve this choice.
The monotonicity lemma supplies universal truthfulness and
individual rationality. Finally,
\[
 c-\frac{4c^2}{(c+1)^2}
 =\frac{c(c-1)^2}{(c+1)^2}>0
 \quad\text{for }c>1.
\]
At $c=1$ the chosen sample probability is zero and the mechanism
is ordinary welfare maximization with the same tie-breaking rule.
\end{proof}

\subsection{Comparison and a lower bound}

For $n\ge3$, the sampling mechanism gives the smaller factor for
$1\le c<3+2\sqrt{3}\approx6.4641$, and the SOS-only mechanism gives
the smaller factor above this cutoff. At the cutoff both give $3$.
For $n=2$, Corollary~\ref{unres:pair} and Proposition~\ref{param:lower} give the tight factor $2-1/c$, even on the SOS subclass.

For $n\ge3$ and arbitrary finite signal alphabets, the tight dependence on $c>1$ remains open in general.
{The following two-bidder lower bound applies even to mechanisms that are truthful in expectation,
and hence to every universally truthful mechanism. The valuations
are additive in signals.}

\begin{proposition}\label{param:lower}
{For every $c\ge 1$, the worst-case approximation factor of any ex-post
truthful-in-expectation mechanism on monotone SOS valuations satisfying
$c$-single crossing is at least $2-1/c$.} This holds with two bidders and
one informative binary signal.
\end{proposition}
\begin{proof}
The case $c=1$ is immediate. For $c>1$, let $s_1\in\{0,1\}$ and
take
\[
 v_1(\mathbf{s})=1+Hs_1,\qquad
 v_2(\mathbf{s})=cHs_1,
\]
where $H$ is sufficiently large that $cH>1+H$.
The valuations are nonnegative, monotone, additive in signals, and
$c$-SC. At $s_1=0$, an $\alpha$-approximation requires
$x_1(0)\ge1/\alpha$. Since bidder $1$'s own value strictly increases,
truthfulness in expectation requires $x_1(1)\ge x_1(0)$.
Feasibility then bounds high-signal welfare by
\[
 x_1(1)(1+H)+(1-x_1(1))cH
 \le cH-\frac{(c-1)H-1}{\alpha}.
\]
Comparing this upper bound with the required welfare $cH/\alpha$
gives
$\alpha\ge 2-\frac1c-\frac1{cH}$. Letting $H$ grow proves the claim. Adding zero-valued bidders gives the same lower bound for every $n\ge 2$.
\end{proof}

\begingroup
A separate lower bound for universal truthfulness follows by adapting the three-bidder construction from the SOS-only setting.

\begin{corollary}\label{param:universal-lower}
For every $c\ge1$ and every $n\ge3$, the worst-case approximation
factor of any universally ex-post truthful mechanism on monotone
SOS valuations satisfying $c$-single crossing is at least
$3c/(c+2)$. This lower bound holds for linear valuations.
\end{corollary}
\begin{proof}
The claim at $c=1$ is immediate. Fix $c>1$. In the construction of
Theorem~\ref{sosu:lower}, give each of the three bidders the value
$v_i(\mathbf{s})=s_{i+1}+s_i/c$, with indices taken modulo three.
The valuations are SOS by linearity. Increasing $s_i$ by $\Delta$
raises bidder $i$'s own value by $\Delta/c$ and her predecessor's
value by $\Delta$, which verifies $c$-single crossing. Choose the
spacing parameter $B>c/(c-1)$ and put $\delta=1/c+1/B<1$.
At the profile represented by the edge $(a,u)\to(a+1,v)$, we have
$s_a=h(u)$, $s_{a+1}=h(v)$, and $s_{a+2}=0$. Since $u<v$,
we have $h(v)\le h(u)/B$. Bidder $a+2$ is therefore the unique
optimum, of value $h(u)$, and each rival has value at most
$\delta h(u)$. Each bidder's value still increases strictly
in her own signal, so the same directed-cut argument bounds the
probability of selecting the optimum, averaged over the sampled edge,
by $1/3+1/\sqrt L$. Hence some profile has expected welfare at most
\[
 \left[\delta+(1-\delta)\left(\frac13+\frac1{\sqrt L}\right)\right]
 \operatorname{OPT}(\mathbf{s}).
\]
Letting $B$ and $L$ grow gives a limiting welfare fraction
$(c+2)/(3c)$. Additional zero-valued bidders extend the bound to
every $n\ge3$.
\end{proof}
\endgroup

{Theorem~\ref{thm:sos-parameter-sampling} gives the exact
worst-case guarantee for the family $S_p$. With at least three bidders
{the two lower bounds above and the combined upper bound give the
following interval for the best factor achievable by a universally truthful mechanism}
\[
 \left[\max\left\{2-\frac1c,\frac{3c}{c+2}\right\},
       \ \min\left\{\frac{4c^2}{(c+1)^2},3\right\}\right].
\]
The three-bidder lower bound is stronger for $c>2$. At $c=1$ both
ends of the interval equal one. As $c$ grows, the lower bound tends to
$3$, the exact factor under SOS alone.}

\section{Further results for one-rival valuations}
\subsection{Truthfulness in expectation with one rival}\label{app:rival-tie}
In this appendix, we contrast the universal truthfulness guarantee with the tight guarantee under truthfulness in expectation.

\begin{proposition}
For public monotone one-rival valuations, the tight ex-post truthful-in-expectation approximation factor is $2$ if the dependency graph has an edge and $1$ otherwise. The lower bound with an edge holds even for binary signals and additive SOS valuations.
\end{proposition}
\begin{proof}
We specialize the candidate argument of Eden, Goldner, and Zheng~\cite[proof of Theorem~4.1]{EGZ22} to public valuation functions. Fix a strict priority order. Call $i$ a candidate if $v_i(\mathbf s)$ beats $v_j(0_i,\mathbf s_{-i})$ for every $j\ne i$, breaking each tie by that order. The highest-priority efficient bidder $h$ qualifies by monotonicity. If $i\ne h$ and $v_h$ does not depend on $s_i$, then $h$'s comparison value is unchanged, so $i$ fails. Thus only $h$ and the one rival whose signal may enter $v_h$ can qualify.

Give each candidate probability $1/2$ and withhold any remaining probability. For fixed $\mathbf s_{-i}$ the rival benchmarks are constant and $v_i$ is nondecreasing. If $i$ can qualify, let $t_i$ be her lowest qualifying signal. Charge her $v_i(t_i,\mathbf s_{-i})$ when she wins and zero otherwise. Every qualifying report gives the same expected utility, namely half the difference between her true value and this price. That difference is nonnegative above or at the threshold and nonpositive below it. A nonqualifying report gives zero. This proves ex-post truthfulness in expectation and individual rationality. Since $h$ qualifies, welfare is at least $\operatorname{OPT}(\mathbf s)/2$.

For the lower bound, label the endpoints of a permitted arc so that bidder $2$ may depend on $s_1$. Give bidder $1$ a binary signal, set $v_1=1+s_1$ and $v_2=B s_1$ for $B>2$, and give all other bidders value zero. Write $p$ for bidder $1$'s winning probability at $s_1=0$. By~Lemma~\ref{lem:necessary-monotonicity} her strict own-value increase forces probability at least $p$ at $s_1=1$. The two welfare fractions are at most $p$ and $1-(1-2/B)p$. Their minimum is at most $1/(2-2/B)$, so taking $B$ arbitrarily large rules out every factor below $2$. If $G$ is edgeless, every value depends only on the bidder's own signal and efficient allocation with fixed priority and critical payments is truthful.
\end{proof}

\subsection{Adding SOS and approximate single crossing}\label{rival:finite-c}

We now impose SOS and $c$-single crossing on the same one-rival domain. Write $\chi=\chi_f(G)$.

\begin{theorem}\label{rival:finite-c-main}
Suppose $G$ contains an edge and the valuations are SOS and $c$-SC,
where $c\ge1$. The tight approximation factor for universally
truthful mechanisms is
$\max\!\left\{2-\frac1c,\frac{\chi c}{c+\chi-1}\right\}$.
On a bipartite graph the factor is $2-1/c$. On a graph
whose shortest odd cycle has length $2r+1$, the second term exceeds
the first exactly when $c>r+1$.
\end{theorem}

\begin{proof}
Choose an independent set $A$ before
receiving the reports, with every bidder in $A$ with probability
\[
 q=\min\!\left\{\frac{1}{\chi},\frac{c-1}{2c-1}\right\}.
\]
Section~\ref{rival:mechanism} gives an independent-set distribution
with marginals $1/\chi$.
Using that distribution with probability $q\chi$ and taking
$A=\varnothing$ otherwise gives the desired marginals. Here the
members of $A$ supply signals and the bidders outside $A$ are
eligible. Use the score rule of Appendix~\ref{subsec:sos-parameter-rule}.
An eligible bidder $i$ has score $v_i(\mathbf{s})+(c-1)P_i^A(\mathbf{s})$,
where the proxy retains the reports of $i$ and $A$ and sets the other
signals to their minima. By Lemma~\ref{lem:sos-parameter-monotonicity}
the rule for each fixed $A$ is truthful with critical payments.

Fix an optimal bidder $i^\star$, let $M=v_{i^\star}(\mathbf{s})$, and write
$b=v_{i^\star}(s_{i^\star},\mathbf{0}_{-i^\star})$. If $i^\star$ depends on bidder $a$'s signal,
then
\[
 v_a(s_a,\mathbf{0}_{-a})\ \ge\ \frac{M-b}{c}.
\]
Indeed, raising $s_a$ from its minimum at $\mathbf{s}_{-a}$ adds
$M-b$ to $i^\star$'s value. By $c$-SC it adds at least $(M-b)/c$ to $a$'s
value. SOS preserves this lower bound when the other signals are
set to their minima.

On the event $a\in A$, bidder $i^\star$ is eligible with score $cM$, so the
allocation is efficient. On the event $i^\star\in A$, bidder $a$ is eligible
and both her proxy and her full value are at least $(M-b)/c$. Since
each score is at most $c$ times the bidder's full value, the winner is
worth at least $(M-b)/c$. These events are disjoint and each has
probability $q$. On the remaining event, bidder $i^\star$ is eligible with
score $M+(c-1)b$. The expected welfare is therefore at least
\[
 \left(q+\frac{1-q}{c}\right)M
   +\frac{c-1-(2c-1)q}{c}\,b.
\]
If $i^\star$ depends only on her own signal, $b=M$ and the same expression
equals $(1-q)M$. Indeed, $i^\star$ is eligible with probability $1-q$
and the allocation is then efficient. The
coefficient of $b$ is nonnegative by our choice of $q$. Substituting
the two possible values of $q$ gives the asserted universal factor.

The two-bidder example in Proposition~\ref{param:lower} uses a single
directed dependency and embeds on any edge of $G$. It proves the
first term, $2-1/c$. To obtain the second term
on an odd cycle of length $g=2r+1$, use the profiles from
Section~\ref{rival:cycle-lower} with
\[
 v_i(\mathbf{s})=s_{i+1}+s_i/c,\qquad h(u)=B^{m-u}.
\]
The functions are linear, SOS, and $c$-SC. For $c>1$ choose $B$ so
large that $\eta=1/c+1/B<1$. At each of these profiles, the designated
bidder has value $M$ and every other bidder has value at most
$\eta M$. The same pairs of profiles force incompatible winners at their common profile.
Lemma~\ref{rival:windows} therefore precludes a probability
strictly greater than $r/g$ of selecting the designated bidder on
every such profile by a fixed positive margin for arbitrarily large $m$.
Consequently the worst-case welfare fraction is at most
$r/g+(1-r/g)\eta$. Sending $B$ to infinity gives the upper bound
$1/\chi+(1-1/\chi)/c$ on the guaranteed welfare fraction. For
a bipartite graph with an edge, $\chi=2$ and $2-1/c\ge 2c/(c+1)$.
At $c=1$ the factor is one. On an odd cycle, substituting
$\chi=(2r+1)/r$ shows that the second term exceeds $2-1/c$
precisely when $c>r+1$.
\end{proof}

{
\section{Private valuation functions preclude a finite deterministic approximation}
\label{app:private-functions}

In the private-function model of \citet{EGZ22,EFGMM23}, bidder $i$'s
type is the pair $(v_i,s_i)$. A deviation may change either or both
reports. Her value for the item is her true function evaluated at the
true signal profile. The functions available to each bidder may be
specified by a publicly known finite menu. Example~1.1 of Eden, Goldner, and Zheng~\cite{EGZ22} gives the private-function impossibility under ordinary single crossing. Their Example~1.2 recounts the public-function SOS impossibility of Eden et al.~\cite[proof of Theorem~4.2(a)]{EFFGK19}. The
following construction satisfies both conditions simultaneously.

\begin{theorem}\label{thm:private-functions-impossible}
For every finite $\alpha\ge1$, there is a single-item instance with two
bidders, binary signals, and finite menus of private valuation functions
on which every deterministic ex-post truthful mechanism fails to
guarantee an $\alpha$-approximation. Every pair of functions in the
product of the two menus is additive over signals and satisfies
ordinary single crossing. Only bidder~$1$'s signal affects a rival.
\end{theorem}

\begin{proof}
Fix a report of the other bidder. The incentive-compatibility argument in Lemma~\ref{lem:necessary-monotonicity} applies equally when the valuation function is part of the bidder's type. By Lemma~\ref{lem:necessary-monotonicity}, the allocation is monotone in the realized value when comparing two types of a bidder at the other bidder's fixed report.
A winning bidder who changes to a type of strictly higher realized
value must still win. A losing bidder who changes to a type of
strictly lower realized value must still lose. With two bidders and
positive optimal welfare, a deterministic mechanism with a finite
approximation guarantee must allocate the item. Thus either change
preserves the winner.

Take $s_1,s_2\in\{0,1\}$ and give the bidders functions of the form
\[
 v_1^a(\mathbf{s})=a+s_1,\qquad
 v_2^{b,d}(\mathbf{s})=b+d s_1+s_2,\qquad
 a,b\ge0,\quad d\in\{0,1\}.
\]
For each bidder the menu consists of the finitely many parameter
choices appearing below. Additivity gives SOS. Raising $s_1$ increases
bidder~$1$'s value by one and bidder~$2$'s by $d\le1$. Raising $s_2$
increases bidder~$2$'s value by one and leaves bidder~$1$'s value
unchanged. Thus every pair of menu choices satisfies single crossing.

Choose an integer $L>(5\alpha+1)/2$ and set $\delta=1/(4L)$. Fix
$s_2=0$ throughout. Initially $s_1=0$, $a=2$, $b=0$, and $d=1$.
The values are $(2,0)$, so bidder~$1$ must win. At the beginning of
a round, write $(X,Y)$ for the two values, with $s_1=0$, $d=1$,
and bidder~$1$ winning. Make the following unilateral changes, keeping
the other bidder's type fixed at every step.
\[
\begin{array}{cclcc}
\toprule
 \text{Step}&\text{Bidder}&\text{New type parameters}
   & v_1 & v_2\\
\midrule
 1&1&(s_1,a)=(1,X+\delta-1)  &X+\delta &Y+1\\
 2&2&(d,b)=(0,Y+1-\delta)    &X+\delta &Y+1-\delta\\
 3&1&(s_1,a)=(0,X+2\delta)   &X+2\delta&Y+1-\delta\\
 4&2&(d,b)=(1,Y+1-2\delta)   &X+2\delta&Y+1-2\delta\\
\bottomrule
\end{array}
\]
In steps 1 and 3 the winner's value rises by $\delta$. In steps 2 and
4 the loser's value falls by $\delta$. The incentive inequalities
therefore keep bidder~$1$ as the winner throughout. All intercepts
stay nonnegative, and the last row has $s_1=0$ and $d=1$, as
required to start another round.

After $L$ rounds bidder~$1$ still wins with value
$2+2L\delta=5/2$. Bidder~$2$ has value
$L(1-2\delta)=L-1/2>\alpha(5/2)$. This contradicts the proposed
guarantee.
\end{proof}
}

\end{document}